\documentclass[
  aps,        %
  prx,   %
  reprint,   %
  amsmath,
  superscriptaddress,
  amssymb,
  amsfonts
]{revtex4-2}

\usepackage[T1]{fontenc}
\usepackage[english]{babel}   %
\babelprovide[import=de]{de}   %
\makeatletter
\let\l@en\l@english

\makeatother
\usepackage{graphicx}
\usepackage{chemformula}
\usepackage{csquotes}
\usepackage{tabularx}
\usepackage{rotating}
\usepackage{xspace}
\usepackage{makecell}
\usepackage{array}
\usepackage{booktabs}
\usepackage{siunitx}
\usepackage{bm}
\usepackage{hyperref}

\newcommand*\FeII{\ch{Fe^{2+}}\xspace}
\newcommand*\FeIII{\ch{Fe^{3+}}\xspace}

\DeclareSIUnit\angstrom{\text{\AA}}
\DeclareSIUnit\bar{bar}
\DeclareSIUnit\elementarycharge{\ensuremath{\mathit{e}}}
\DeclareSIUnit\bohrmagneton{\ensuremath{\mu_\mathrm{B}}}
\DeclareSIUnit[number-unit-product = {}]\percent{\%}
\DeclareSIUnit[per-mode = power]\reciprocalangstrom{\per\angstrom}
\DeclareSIUnit[per-mode = power]\reciprocalfemtosecond{\per\femto\second}
\newcolumntype{Y}{>{\centering\arraybackslash}X}

\begin{document}

\title{Machine learning interatomic potentials for electrochemistry: Merging GRACE with ACKS2 charge equilibration}
\author{Linus C. Erhard}
\email{linus.erhard@tuwien.ac.at}
\affiliation{\em Institute of Materials Chemistry, TU Wien, A-1060 Vienna, Austria}
\affiliation{\em ICAMS, Ruhr-Universität Bochum, Bochum, Germany}

\author{Johannes Sch\"{o}rghuber}
\affiliation{\em Institute of Materials Chemistry, TU Wien, A-1060 Vienna, Austria}

\author{Liangzhao Huang}
\affiliation{\em ICAMS, Ruhr-Universität Bochum, Bochum, Germany}
\author{Yury Lysogorskiy}
\affiliation{\em ICAMS, Ruhr-Universität Bochum, Bochum, Germany}
\author{Aleix Comas-Vives}
\affiliation{\em Institute of Materials Chemistry, TU Wien, A-1060 Vienna, Austria}
\author{Ralf Drautz}
\affiliation{\em ICAMS, Ruhr-Universität Bochum, Bochum, Germany}
\author{Georg K. H. Madsen}
\affiliation{\em Institute of Materials Chemistry, TU Wien, A-1060 Vienna, Austria}

\begin{abstract}
    Simulating electrified systems on the required length and time scales to match experimental observations is a central challenge in atomistic modeling. Machine learning potentials are in principle able to reach these time scales; however, they typically fail to include the required physics in the form of charge transfer, long-range interactions, and different electrochemical potentials. In this work, we connect the graph atomic cluster expansion (GRACE) machine learning interatomic potential scheme with atom-condensed Kohn--Sham density functional theory approximated to second order (ACKS2), an advanced charge equilibration scheme. We train the model on density functional theory (DFT) calculations with fixed atom-centered external potentials, which can probe the electronic response of both metals and insulators. We show that the model is able to appropriately differentiate between metallic and dielectric response. Finally, we apply this model to two systems, electrified copper--water interfaces and solvated iron ions in water. In molecular dynamics simulations of a water film between two copper electrodes held at a fixed voltage, the model reproduces the characteristic response of the water in contact with the electrodes, which turns its hydrogen atoms toward the negative electrode and chemisorbs on the positive one. Moreover, since the model takes oxidation states as input, it provides separate diabatic potential energy surfaces for \FeII{} and \FeIII{}, which allows us to calculate the reorganization energy of the \FeII/\FeIII{} self-exchange reaction.
\end{abstract}

\maketitle

\section{Introduction}
Machine learning interatomic potentials (MLIPs) have revolutionized atomistic modeling by enabling large-scale, long-time simulations with an accuracy close to density functional theory (DFT)~\cite{jacobsPracticalGuideMachine2025}.
However, most current MLIPs are local~\cite{behlerGeneralizedNeuralNetworkRepresentation2007, drautzAtomicClusterExpansion2019} or semilocal~\cite{bochkarevMultilayerAtomicCluster2022, batatiaDesignSpaceE3equivariant2025, batatiaMACEHigherOrder2022, bochkarevGraphAtomicCluster2024} and therefore cannot describe long-range electrostatics or nonlocal charge transfer.
Both are essential at electrified interfaces in electrocatalysis and batteries, where the electric double layer, the screening response of the electrode, and the applied electrode potential govern the interfacial structure and reactivity~\cite{aouichaouiMachineLearningPotentials2026b, parkMachineLearningInteratomica}.

In recent years, considerable effort has been devoted to including long-range electrostatics in MLIPs, for example through atomic charges predicted from the local environment~\cite{artrithHighdimensionalNeuralnetworkPotentials2011}, latent quantities learned only from energies and forces~\cite{chengLatentEwaldSummation2025, kosmalaEwaldbasedLongRangeMessage2023}, or learned positions of Wannier centers~\cite{zhangDeepPotentialModel2022, gaoSelfconsistentDeterminationLongrange2022}.
Since these approaches only assign or polarize charge locally, however, none of them can transfer electrons between distant parts of the system or distribute a given total charge globally.
Combining MLIPs with charge equilibration (QEq)~\cite{rappeChargeEquilibrationMolecular1991} removes this restriction, because the charges are obtained by a global minimization under a total-charge constraint~\cite{ghasemiInteratomicPotentialsIonic2015, farajiHighAccuracyTransferability2017, koFourthgenerationHighdimensionalNeural2021, rinaldiChargeconstrainedAtomicCluster2025, vondrakIntegratingChargeEquilibration2026}.
Although the QEq parameters can then be learned flexibly from the local environment, these models inherit the spurious long-range charge transfer and over-polarization under applied fields~\cite{vondrakPushingChargeEquilibrationbased2025} known from classical QEq~\cite{leewarrenOriginControlSuperlinear2008, mathieuSplitChargeEquilibration2007}.
Because the QEq energy depends only on the atomic charges, moving charge through a material costs nothing beyond the energy of the final charge distribution. In equilibrium, the electronic chemical potential is therefore uniform across all atoms, as in a metal, and an applied field drives charge to the surfaces of any material~\cite{leewarrenOriginControlSuperlinear2008}.
For the same reason, separated fragments dissociate into species with fractional charges~\cite{chenQTPIEChargeTransfer2007}.
Electrochemical systems, however, require both the metallic behavior of the electrodes and the insulating behavior of the electrolyte.

Several approaches have been proposed to overcome these limitations for classical potentials.
In split-charge equilibration (SQE), charge is transferred between bonded neighbors, and each transfer is penalized by a bond hardness~\cite{nistorGeneralizationChargeEquilibration2006}.
QEq is recovered within bond-connected systems when all bond hardnesses vanish, whereas a finite bond hardness yields dielectric behavior with a finite band gap and a dielectric susceptibility, $\varepsilon_\mathrm{r}-1$, that is inversely proportional to the bond hardness~\cite{muserChemicalHardnessMolecules2012}, as well as asymptotically linear polarizability scaling~\cite{leewarrenOriginControlSuperlinear2008}.
SQE can therefore describe both metals and dielectrics within a single framework~\cite{muserChemicalHardnessMolecules2012}.
A bond hardness that increases as a bond is stretched additionally yields neutral dissociation products~\cite{mathieuSplitChargeEquilibration2007}.
Assigning formal oxidation states to the atoms further allows integer charges to be exchanged between atoms~\cite{muserChemicalHardnessMolecules2012, dappTimedependentNonequilibriumChargetransfer2013}; this redoxSQE method has been used to simulate the discharge of a generic nano-battery~\cite{dappRedoxReactionsEmpirical2013}.
While SQE was originally introduced phenomenologically, its rigorous justification came later with atom-condensed Kohn--Sham DFT approximated to second order (ACKS2), which was derived directly from Kohn--Sham DFT and is mathematically equivalent to SQE with reference charges~\cite{verstraelenACKS2AtomcondensedKohnSham2013}.
In ACKS2, the split charges between neighboring atoms are replaced by one potential per atom, so that the number of unknowns grows with the number of atoms instead of the number of atom pairs.

Some of these ideas have already been implemented in machine learning potentials.
ACKS2 with machine-learned parameters has been implemented in the PiNN framework (PiNet-$\chi$)~\cite{shaoFinitefieldCouplingLearning2022, liPiNNEquivariantNeural2025} and in an equivariant MLIP~\cite{hanChargeConsistentLongRangeMachineLearned2026}; however, these models have only been trained on molecular polarizabilities or on ground-state data.
Inspired by split-charge models, a local split-charge MACE model predicts the charge transferred between neighboring atoms on top of formal oxidation states~\cite{parkerFalseMetallizationShortRanged2026}; however, this prediction is purely local.
Following a different direction inspired by DFT, self-consistent MACE models obtain the charge density either by minimizing a learned energy functional or by fixed-point iteration in the electrostatic potential~\cite{baldwinDesignSpaceSelfConsistent2026}.
The self-consistent MACE models separate fragments into near-integer charges and reproduce both metallic and dielectric screening at metal--water interfaces, which MACE-QEq does not~\cite{baldwinDesignSpaceSelfConsistent2026}.

Data generation for these models is challenging.
Some approaches learn only from field-free data, such as energies and forces~\cite{wangIonmodulatedStructureProton2026a} or Wannier centroids~\cite{zhuMachineLearningPotential2025}, but reliable simulations of electrochemical environments require training data that also contain the response to an applied bias.
This response has been obtained from atomic polar tensors~\cite{jollMachineLearningElectric2024}, molecular polarizabilities~\cite{shaoFinitefieldCouplingLearning2022, dufilsPiNNwallHeterogeneousElectrode2023}, counterions~\cite{kamBenchmarkingShortrangeMachine2026}, implicit solvents~\cite{wangConstantPotentialMachineLearning2025, bergmannMachineLearningEnergetics2025}, computational counter electrodes~\cite{yangMacroDipoleConstrainedLearningAtomic2026}, and electric fields applied via the Berry phase~\cite{umariInitioMolecularDynamics2002, zhangUniversalMachineLearning2023, anderssonElectronicResponseCharge2025, fengMachineLearningAccelerated2025} or across slabs with vacuum regions~\cite{baldwinDesignSpaceSelfConsistent2026}.
These approaches are either limited to insulators and molecules or require a specific geometry, such as an electrode--electrolyte interface or a slab with vacuum.
Constrained DFT can in principle be applied to any system~\cite{xieIncorporatingElectronicInformation2020}, but it is expensive, because the Lagrange multipliers have to be optimized in addition to the self-consistent field iterations, and it relies on atomic weight functions, which are not uniquely defined.

In this work, we combine ACKS2 with the graph atomic cluster expansion (GRACE)~\cite{bochkarevGraphAtomicCluster2024}.
GRACE predicts the electronegativities and atomic hardnesses from the local environment, and its many-body atomic features also determine the environment dependence of the bond softnesses, which correspond to inverse bond hardnesses.
In contrast to earlier machine-learned QEq models, the bond softnesses determine whether a material responds like a metal or like a dielectric, and their decay at the cutoff keeps separated fragments at integer charges.
Since ACKS2 itself is derived from constrained DFT~\cite{verstraelenACKS2AtomcondensedKohnSham2013}, constrained DFT calculations are the natural training data for it.
They give the DFT energy as a function of the atomic charges, which is the quantity that ACKS2 approximates.
We use a simplified variant in which the atom-centered potentials are fixed rather than optimized to reach target populations.
This requires only a single self-consistent calculation per perturbation.
Like constrained DFT in general, it can be applied to both metals and insulators.
We show that the resulting models clearly distinguish between metallic and dielectric screening and give Born effective charges in good agreement with DFT calculations.
Lastly, we showcase the usefulness of the approach for two systems.
We apply a voltage between two copper electrodes coupled by an external circuit, which reveals the reorientation and chemisorption of water at the electrified interface.
Because the oxidation states enter as input, the model also provides separate diabatic potential energy surfaces for different charge states, which we use to calculate the reorganization energy of the \FeII/\FeIII{} self-exchange reaction in water.

\section{Methods}

\subsection{SQE and ACKS2}

To introduce ACKS2~\cite{verstraelenACKS2AtomcondensedKohnSham2013}, we first consider the simpler but mathematically equivalent formulation of SQE. We begin by recalling the conventional QEq energy expression and subsequently show how introducing explicit charge transfer between neighboring atoms modifies the model.

The QEq energy is a function of the atomic charges:
\begin{equation}
  E_{\mathrm{QEq}}(\mathbf{Q})
  =
  \frac{1}{2}\mathbf{Q}^T(\mathbf{J}+\mathbf{K})\mathbf{Q}
  + \boldsymbol{\chi}^T\mathbf{Q},
  \label{eq:qeq}
\end{equation}
where \(\mathbf{Q}\) is the atomic charge vector,
\(\boldsymbol{\chi}\) is the vector of electronegativities, and
\(\mathbf{K}\) is the diagonal matrix of atomic hardnesses.
The Coulomb matrix \(\mathbf{J}\) describes interactions between
Gaussian atomic charge distributions. For an isolated system,
its elements are, in atomic units,
\begin{equation}
  J_{ij}
  =
  \begin{cases}
    \displaystyle
    \frac{
      \operatorname{erf}\!\left(
        r_{ij}/\sqrt{2(\sigma_i^2+\sigma_j^2)}
      \right)
    }{r_{ij}},
    & i\neq j, \\[10pt]
    \displaystyle
    \frac{1}{\sqrt{\pi}\,\sigma_i},
    & i=j,
  \end{cases}
  \label{eq:coulomb_matrix}
\end{equation}
where \(r_{ij}=|\mathbf{R}_i-\mathbf{R}_j|\) is the interatomic
distance and \(\sigma_i\) is the Gaussian width of atom \(i\).
The diagonal elements represent Gaussian self-interactions.
The Gaussian widths \(\sigma_i\) are the covalent radii of the elements~\cite{corderoCovalentRadiiRevisited2008}.
For periodic cells, \(\mathbf{J}\) is evaluated by Ewald summation~\cite{ewaldBerechnungOptischerUnd1921}.

In contrast, SQE describes the charge distribution in terms of
split charges \(p_{ij}\), representing charge transfer between
atoms \(i\) and \(j\). The charge of atom \(i\) is its reference
charge \(Q_i^{\mathrm{ref}}\) plus the sum of its split
charges~\cite{dappRedoxReactionsEmpirical2013,nistorGeneralizationChargeEquilibration2006}:
\begin{equation}
  Q_i=Q_i^{\mathrm{ref}}+\sum_{j\neq i}p_{ij},
  \qquad
  p_{ij}=-p_{ji}.
  \label{eq:split_charges}
\end{equation}
Because the split charges are antisymmetric, the total charge
\(\sum_i Q_i=\sum_i Q_i^{\mathrm{ref}}\) is conserved without an
additional constraint. Each split charge carries an energy penalty
given by the bond hardness \(\kappa_{ij}\geq 0\), which adds a term
to the QEq energy:
\begin{equation}
  \begin{aligned}
    E_{\mathrm{SQE}}(\mathbf{p}) ={}&
      \frac{1}{2}\mathbf{Q}^T\mathbf{J}\mathbf{Q}
      + \frac{1}{2}\Delta\mathbf{Q}^T\mathbf{K}\Delta\mathbf{Q}
      + \boldsymbol{\chi}^T\Delta\mathbf{Q} \\
    &+ \frac{1}{2}\mathbf{p}^T\boldsymbol{\kappa}\,\mathbf{p},
  \end{aligned}
  \label{eq:sqe}
\end{equation}
where \(\Delta\mathbf{Q}=\mathbf{Q}-\mathbf{Q}^{\mathrm{ref}}\)
is the change in atomic charge relative to the reference state,
\(\mathbf{p}\) is the vector of split charges \(p_{ij}\) with \(i<j\), and
\(\boldsymbol{\kappa}\) is the diagonal matrix of the corresponding bond
hardnesses \(\kappa_{ij}(r_{ij})\).
The Coulomb energy is evaluated with the full atomic charges,
whereas the hardness and electronegativity terms act on the charge
changes.
The remaining parameters have analogous meanings to those in QEq.
The equilibrium split charges satisfy~\cite{nistorGeneralizationChargeEquilibration2006}
\begin{equation}
  \frac{\partial E_{\mathrm{SQE}}}{\partial p_{ij}}=0,
  \label{eq:sqe_stationarity}
\end{equation}
which gives a system of equations with one unknown per independent
split charge associated with a finite bond hardness. This system
can therefore be quite
large.

Bond hardness is closely related to the material's band
gap~\cite{muserChemicalHardnessMolecules2012}. As the bond hardness
approaches zero, SQE reduces to QEq and the system responds like
a metal. Finite bond hardness gives a finite dielectric constant,
as expected for an insulator. The bond hardness depends on the
interatomic distance. In earlier work, it was usually modeled by
a function that diverges at a cutoff
radius~\cite{mathieuSplitChargeEquilibration2007}, making charge
transfer over larger distances infinitely expensive. This leads
to correct dissociation behavior, with separated fragments
retaining integer charges.

This raises the question of which integer charge each fragment
carries. Since long-range charge transfer is limited, the total
charge of each disconnected cluster is set by the sum of its
reference charges \(Q_i^{\mathrm{ref}}\). A natural choice for
these reference charges is the formal oxidation state of each atom.
As a consequence, the charge state of a fragment is no longer a
function of the current atomic positions alone but depends on the
history of the system. For example, whether a dissociating NaCl
molecule produces two neutral atoms or a Na\(^+\)/Cl\(^-\) ion pair
is determined by the oxidation states assigned to the atoms,
rather than by the final geometry. Dapp and M\"user made this
history dependence explicit by allowing the oxidation states to
change by integer amounts during a simulation. This allows SQE
to describe redox reactions, battery discharge, and contact
electrification~\cite{dappTimedependentNonequilibriumChargetransfer2013,dappRedoxReactionsEmpirical2013}.

Instead of split charges, ACKS2 uses the atom-condensed changes of the
Kohn--Sham potential \(U_i\) as additional variables, which can also be
interpreted as local deviations of the electron chemical potential from the
global Fermi level. Its energy functional is
\begin{equation}
  \begin{aligned}
    E_{\mathrm{ACKS2}}(\Delta\mathbf{Q},\mathbf{U}) ={}&
      \frac{1}{2}\mathbf{Q}^T\mathbf{J}\mathbf{Q}
      + \frac{1}{2}\Delta\mathbf{Q}^T\mathbf{K}\Delta\mathbf{Q} \\
    &+ \boldsymbol{\chi}^T\Delta\mathbf{Q}
      + \Delta\mathbf{Q}^T\mathbf{U} \\
    &+ \frac{1}{2}\mathbf{U}^T\mathbf{X}\mathbf{U},
  \end{aligned}
  \label{eq:acks2_energy}
\end{equation}
where \(\mathbf{Q}=\mathbf{Q}^{\mathrm{ref}}+\Delta\mathbf{Q}\),
\(\mathbf{J}\), \(\mathbf{K}\), and
\(\boldsymbol{\chi}\) are defined as in Eq.~\eqref{eq:sqe}, and
\(\mathbf{X}\) is the bond-softness matrix. Its off-diagonal
elements are the bond softnesses \(s_{ij}\), which decay smoothly
to zero at the cutoff radius and are the inverses of the bond
hardnesses~\cite{verstraelenACKS2AtomcondensedKohnSham2013}.
Its diagonal elements make every row sum to zero:
\begin{equation}
X_{ij} =
\begin{cases}
s_{ij}(r_{ij}) = \dfrac{1}{\kappa_{ij}(r_{ij})} \geq 0,
    & i \neq j, \\[6pt]
-\displaystyle\sum_{k\neq i} X_{ik},
    & i = j.
\end{cases}
  \label{eq:x_matrix}
\end{equation}
The matrix \(\mathbf{X}\) is therefore negative semidefinite.
The ground-state energy is given by the saddle point of
\(E_{\mathrm{ACKS2}}\), which is a minimum with respect to the
charge deviations and a maximum with respect to the potentials:
\begin{equation}
  \begin{aligned}
    E_0 ={}&
      \min_{\Delta\mathbf{Q}}\,
      \max_{\mathbf{U}}\,
      E_{\mathrm{ACKS2}}(\Delta\mathbf{Q},\mathbf{U}) \\
    &\text{subject to}\quad
      \sum_i\Delta Q_i=0,
      \qquad
      \sum_i U_i=0.
  \end{aligned}
  \label{eq:acks2_minmax}
\end{equation}

The first constraint conserves the total charge. The second fixes
the additive constant in the potentials, which arises because
the rows of \(\mathbf{X}\) sum to zero. With the Lagrange
multipliers \(\mu_{\mathrm{mol}}\) and \(\nu\) for these two constraints,
the stationarity conditions form the linear system
\begin{equation}
  \begin{pmatrix}
    \mathbf{J}+\mathbf{K} & \mathbf{I} & \mathbf{1} & \mathbf{0} \\
    \mathbf{I} & \mathbf{X} & \mathbf{0} & \mathbf{1} \\
    \mathbf{1}^T & \mathbf{0}^T & 0 & 0 \\
    \mathbf{0}^T & \mathbf{1}^T & 0 & 0
  \end{pmatrix}
  \begin{pmatrix}
    \Delta\mathbf{Q} \\
    \mathbf{U} \\
    \mu_{\mathrm{mol}} \\
    \nu
  \end{pmatrix}
  =
  \begin{pmatrix}
    -\boldsymbol{\chi}-\mathbf{J}\mathbf{Q}^{\mathrm{ref}} \\
    \mathbf{0} \\
    0 \\
    0
  \end{pmatrix},
  \label{eq:acks2_system}
\end{equation}
where \(\mathbf{I}\) is the identity matrix and \(\mathbf{1}\)
is a vector of ones. The term \(\mathbf{J}\mathbf{Q}^{\mathrm{ref}}\),
the electrostatic potential of the reference charges, enters because
the Coulomb energy depends on the full charges.
The matrix is symmetric but indefinite,
reflecting the saddle-point character of
Eq.~\eqref{eq:acks2_minmax}. The multiplier \(\mu_{\mathrm{mol}}\) can be
interpreted as the electron chemical potential of the whole system,
whereas \(\nu\) vanishes at the solution. The charges follow
from \(\mathbf{Q}=\mathbf{Q}^{\mathrm{ref}}+\Delta\mathbf{Q}\).

\subsection{Combining ACKS2 with GRACE}
\label{ssec:grace}

\begin{figure*}
    \centering
    \includegraphics[width=1.0\linewidth]{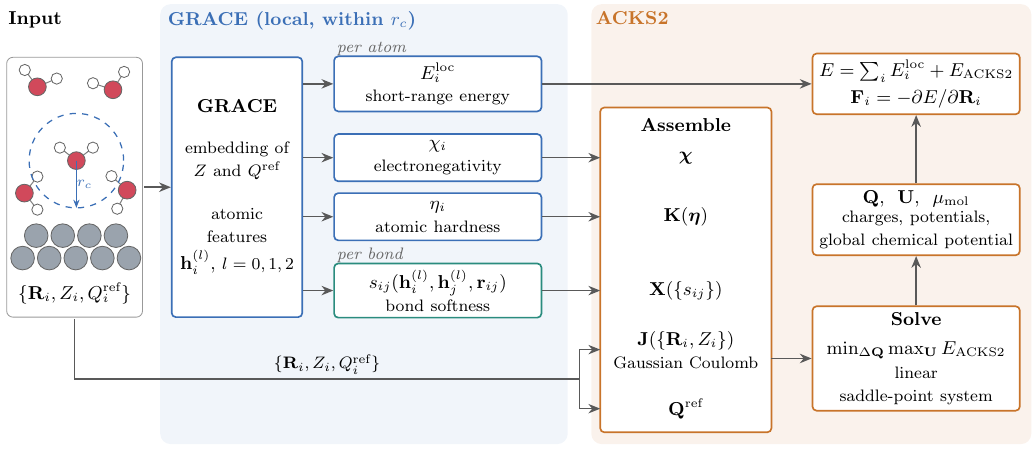}
    \caption{Overview of the model. The local atomic environment $\mathbf{R}_i$, the chemical species $Z_i$, and
the oxidation states $Q_i^{\mathrm{ref}}$ are the inputs of a local GRACE model. From these it
predicts for each atom the short-range energy $E_i^{\mathrm{loc}}$, the
electronegativity $\chi_i$, and the atomic hardness $\eta_i$. The bond softness $s_{ij}$ is a property of a bond rather
than of an atom: it is expanded in a fixed radial basis of the bond length,
with coefficients predicted from bond-symmetric combinations of the many-body
GRACE features of both atoms. The oxidation states also serve as the reference
charges around which the ACKS2 energy is expanded. Together with the Coulomb
matrix $\mathbf{J}$ of atom-centered Gaussian charge densities (Ewald-summed for
periodic cells), these quantities define the ACKS2 linear system. Its solution
gives the atomic charges $\mathbf{Q}$, the atomic potentials $\mathbf{U}$, and
the global electron chemical potential $\mu_{\mathrm{mol}}$. The total energy
$E = \sum_i E_i^{\mathrm{loc}} + E_{\mathrm{ACKS2}}(\Delta\mathbf{Q},\mathbf{U})$ is
evaluated at this solution, and the forces follow by automatic differentiation.
}
    \label{fig:acks2_architecture}
\end{figure*}

The general overview of our approach is depicted in Fig.~\ref{fig:acks2_architecture}.
First, we split the total energy into the sum of local atomic energies $E_i^{\mathrm{loc}}$ and the ACKS2 energy $E_{\mathrm{ACKS2}}$.

\begin{equation}
    E_{\mathrm{total}} = E_{\mathrm{ACKS2}}+\sum_i E_i^{\mathrm{loc}}
    \label{eq:etotal}
\end{equation}

As in Ref.~\citenum{rinaldiChargeconstrainedAtomicCluster2025}, both the electronegativities and the atomic hardnesses are predicted from the local environment.
We use a single GRACE model with a shared many-body basis and separate readouts for the local energy $E_i^{\mathrm{loc}}$, the electronegativity $\chi_i$, and the hardness.
The oxidation states enter in three ways.
First, the embedding of every neighbor combines its element with its oxidation state, so that the atomic features depend on the oxidation states in the environment.
Second, an element that occurs in several oxidation states, such as Fe in the Fe--Cl--H$_2$O model, has a separate correction of the readouts for each oxidation state.
Third, the oxidation states are the reference charges $Q_i^{\mathrm{ref}}$ of the ACKS2 energy.
Since $\mathbf{J}$ already contains the Gaussian self-interaction, $\mathbf{K}$ is an additional hardness. Keeping it nonnegative guarantees that $\mathbf{J}+\mathbf{K}$ is positive definite for every geometry, so that the charges have a unique minimum. This is achieved by passing the readout $\eta_i$ through a softplus function, $K_{ii}=\operatorname{softplus}(\eta_i)$.
In addition to the atomic parameters in ACKS2, we predict the bond
softnesses, which are properties of neighboring atom pairs.
The bond softness is given by
\begin{equation}
\begin{aligned}
  s_{ij}
  &=
  \sum_{k=1}^{N_G}
  \operatorname{softplus}
  \!\left(c_{\tau_{ij},k}+\delta c_{ij,k}\right)
  G_k(r_{ij}),\\
  G_k(r)
  &=
  \exp\!\left[-\frac{(r-r_k)^2}{w^2}\right]
  f_{\mathrm{env}}(r).
\end{aligned}
\label{eq:sij}
\end{equation}
Each softness is expanded in $N_G$ Gaussian basis functions,
whose centers $r_k$ are evenly distributed between zero and
the cutoff radius $r_c$. The width $w$ equals the spacing between
neighboring centers. Finally, we use a nonnegative polynomial
cutoff function $f_{\mathrm{env}}$.

The prefactors of the Gaussians are always positive and depend
on two contributions. The first is a trainable baseline parameter
$c_{\tau_{ij},k}$, which depends only on the elements and oxidation
states of the two neighbors. Here, $\tau_{ij}$ denotes the unordered
pair of element--oxidation-state combinations, so that
$\tau_{ij}=\tau_{ji}$. The second contribution,
$\delta\mathbf c_{ij}=(\delta c_{ij,1},\dots,\delta c_{ij,N_G})$,
is environment-dependent and serves as a correction to the
baseline behavior. This correction is predicted by a multilayer
perceptron (MLP) based on bond features $\boldsymbol\phi_{ij}$:
\begin{equation}
  \delta\mathbf c_{ij}
  =
  \operatorname{MLP}\!\left(\boldsymbol\phi_{ij}\right).
  \label{eq:mlp}
\end{equation}

An essential requirement for these bond features is that they
are invariant under translations and rotations of the entire
atomic configuration, as well as under exchange of the bonding
atoms and their environments. To avoid defining completely new
descriptors for each bond, we construct bond features from atomic
features. Each atom has scalar features $h^{(0)}_{i\alpha}$,
vector features $\mathbf h^{(1)}_{i\beta}$, and symmetric traceless
tensor features $\mathbf h^{(2)}_{i\gamma}$, where $\alpha$,
$\beta$, and $\gamma$ label the channels of each order $l$.

Additionally, we use the unit vector $\mathbf e_{ij}$ along the
bond and the bond length $r_{ij}$. The relation
$\mathbf e_{ij}=-\mathbf e_{ji}$ must be taken into account when
constructing features that are invariant under exchange of the
bonding atoms.

We illustrate this construction for the vector features.
Projecting them along the bond direction gives the swap-even
scalar feature
\begin{equation}
  f_{\parallel,1,ij,\beta}
  =
  \mathbf h^{(1)}_{i\beta}\cdot\mathbf e_{ij}
  -
  \mathbf h^{(1)}_{j\beta}\cdot\mathbf e_{ij}.
  \label{eq:bond_parallel}
\end{equation}
Alternatively, we can construct a swap-even vector feature
perpendicular to the bond direction:
\begin{equation}
\begin{aligned}
  \mathbf f_{\perp,1,ij,\beta}
  &=
  \left[
    \mathbf h^{(1)}_{i\beta}
    -
    \left(\mathbf h^{(1)}_{i\beta}\cdot\mathbf e_{ij}\right)
    \mathbf e_{ij}
  \right]\\
  &\quad+
  \left[
    \mathbf h^{(1)}_{j\beta}
    -
    \left(\mathbf h^{(1)}_{j\beta}\cdot\mathbf e_{ij}\right)
    \mathbf e_{ij}
  \right].
\end{aligned}
\label{eq:bond_perpendicular}
\end{equation}

Rotationally invariant scalar features that do not change sign
under exchange of $i$ and $j$ can be used directly as inputs to
the multilayer perceptron. Vector and tensor features must first
be contracted into rotationally invariant scalars, for example
through scalar products of the transverse vectors. Quantities
that change sign under atom exchange are combined through
products or contractions with another quantity of the same
exchange parity. Similarly, the atomic scalars and tensors can
be combined to systematically construct invariant bond descriptors.

\subsection{Voltage between two electrodes}
\label{ssec:voltage}

Unlike in QEq, an electrolyte between two electrodes is a dielectric in ACKS2, which polarizes but does not conduct charge from one electrode to the other. This, however, rules out the simplest
way of applying a voltage in molecular dynamics (MD) simulations, which is to shift the
electronegativities of the two electrodes against each other~\cite{siepmannInfluenceSurfaceTopology1995, reedElectrochemicalInterfaceIonic2007}. Instead, we follow
the redoxSQE battery simulations of Dapp and M\"user~\cite{dappRedoxReactionsEmpirical2013}.
In effect, the two electrodes are
connected by an external wire across which a voltage is applied (details in
Appendix~\ref{apx:voltage}). The voltage of the ACKS2 model is then
\begin{equation}
    \Phi = \frac{\mathrm{d}E_{\mathrm{circuit}}}{\mathrm{d}q_{\mathrm{ext}}}
         = \mathbf{s}_{\mathrm{inj}}^T \mathbf{U},
         \label{eq:acks2_voltage}
\end{equation}
where $q_{\mathrm{ext}}$ is the charge transferred through the circuit from the
left to the right electrode. The injection vector
$\mathbf{s}_{\mathrm{inj}}$ has entries $+1/N_L$ on the $N_L$ atoms of the left
electrode, $-1/N_R$ on the $N_R$ atoms of the right electrode, and zero
elsewhere. This expression gives the atomic potentials $\mathbf{U}$ of the ACKS2
equations a direct physical meaning. They can be read as local deviations of the
electron chemical potential from the Fermi level, and the voltage is the
difference between their averages over the two electrodes.

\subsection{Training data from DFT with fixed atomic potentials}

The training database consists of two parts. The first contains conventional ground-state DFT calculations for each geometry. The second contains calculations at the same geometries with atom-centered external potentials that induce charge redistribution between atoms. These calculations are described by the functional~\cite{kadukConstrainedDensityFunctional2012}
\begin{equation}
    F[n;\{V_i\}] =
    E^{\mathrm{KS}}[n]
    + \sum_i V_i \int w_i(\mathbf{r})\,n(\mathbf{r})\,\mathrm{d}\mathbf{r},
    \label{eq:fixed_lambda_functional}
\end{equation}
where \(n(\mathbf{r})\) is the electron density, \(w_i(\mathbf{r})\) are atom-centered weight functions, here constructed using a Gaussian Hirshfeld partitioning, and \(V_i\) are the corresponding potential amplitudes. The amplitudes are held fixed while the density is optimized self-consistently at fixed total electron number.

The reference energy used for training is
\begin{equation}
    E_{V}^{\mathrm{ref}}
    = E^{\mathrm{KS}}\! \left[n_{\{V_i\}}\right],
\end{equation}
where \(n_{\{V_i\}}\) minimizes Eq.~\eqref{eq:fixed_lambda_functional}. Thus, the reference energy includes the energetic cost of charge redistribution but excludes the explicit contribution of the applied potentials.

The reference forces, however, are obtained from the negative derivative of the minimized functional \(F\) with respect to the atomic positions at fixed \(\{V_i\}\). They therefore include the contribution associated with the position dependence of the atom-centered weight functions.

These calculations are the natural training data for ACKS2, because ACKS2
itself is derived from constrained
DFT~\cite{verstraelenACKS2AtomcondensedKohnSham2013}. In constrained DFT, the
electron density is optimized at fixed atomic charges defined through the
chosen weight functions $w_i(\mathbf{r})$ in
Eq.~\eqref{eq:fixed_lambda_functional}. Repeating this density optimization for different prescribed charges yields the Kohn--Sham energy as a function of the atomic charges~\cite{rinaldiChargeconstrainedAtomicCluster2025}, and ACKS2 is a second-order approximation of that function. In our calculations, we instead
fix the potentials $V_i$, which correspond to the Lagrange
multipliers of the charge constraints. Fixed potentials and fixed charges are thus related by a Legendre transformation. This procedure still gives the same
Kohn--Sham energy for the resulting atomic charges, so the perturbed
calculations sample this energy function away from the ground state.

Fixing the potentials also makes the calculations cheaper. In conventional constrained DFT, the Lagrange multipliers are adjusted iteratively until prescribed target charges are reached. Since we are not interested in any particular set of charges and only aim to sample diverse non-ground-state charge distributions, a single self-consistent calculation per set of potentials suffices.
A major advantage of this approach is that it can be applied independently of the geometry, whether it is a slab or another structure, and to both conducting and insulating systems. A drawback is that the approach relies on a weight function, which is not a well defined quantity; we therefore fit its widths to reproduce the charges of an established partitioning scheme.

For training configurations generated with applied atomic potentials,
the ACKS2 response is determined by the modified energy functional
\begin{equation}
  \mathcal{F}_V(\Delta\mathbf{Q},\mathbf{U})
  =
  E_{\mathrm{ACKS2}}(\Delta\mathbf{Q},\mathbf{U})
  - \mathbf{V}^T\Delta\mathbf{Q},
  \label{eq:mod_energy_functional}
\end{equation}
where \(\mathbf{V}\) contains the fixed potential amplitudes \(V_i\)
applied to each atom. As in Eq.~\eqref{eq:fixed_lambda_functional},
\(V_i\) couples to the number of electrons on atom \(i\), which changes
by \(-\Delta Q_i\). The additional term modifies only the right-hand
side of the ACKS2 system, yielding
\begin{equation}
  \begin{pmatrix}
    \mathbf{J}+\mathbf{K} & \mathbf{I} & \mathbf{1} & \mathbf{0} \\
    \mathbf{I} & \mathbf{X} & \mathbf{0} & \mathbf{1} \\
    \mathbf{1}^T & \mathbf{0}^T & 0 & 0 \\
    \mathbf{0}^T & \mathbf{1}^T & 0 & 0
  \end{pmatrix}
  \begin{pmatrix}
    \Delta\mathbf{Q}_V \\
    \mathbf{U}_V \\
    \mu_{\mathrm{mol},V} \\
    \nu_V
  \end{pmatrix}
  =
  \begin{pmatrix}
    -\boldsymbol{\chi}-\mathbf{J}\mathbf{Q}^{\mathrm{ref}}+\mathbf{V} \\
    \mathbf{0} \\
    0 \\
    0
  \end{pmatrix}.
  \label{eq:acks2_system_applied}
\end{equation}
Here, \(\Delta\mathbf{Q}_V\) and \(\mathbf{U}_V\) define the constrained
saddle point of the modified functional in
Eq.~\eqref{eq:mod_energy_functional}, which is minimized with respect
to \(\Delta\mathbf{Q}\) and maximized with respect to \(\mathbf{U}\).
The multipliers \(\mu_{\mathrm{mol},V}\) and \(\nu_V\) enforce total-charge
conservation and the potential-gauge constraint, respectively.
The subscript \(V\) denotes the solution in the presence of the
applied potentials.
For a perturbed state, the predicted energy is accordingly
$E_{\mathrm{ACKS2}}(\Delta\mathbf{Q}_V,\mathbf{U}_V)+\sum_i E_i^{\mathrm{loc}}$, which is compared
with $E_V^{\mathrm{ref}}$, whereas the predicted forces are the negative gradient of
$\mathcal{F}_V(\Delta\mathbf{Q}_V,\mathbf{U}_V)+\sum_i E_i^{\mathrm{loc}}$, consistent with the
DFT reference forces.

\subsection{Loss function and regularization}

Within our training process we have the general loss function
which can be expressed as a weighted sum over the individual contributions:
\begin{equation}
    \mathcal L_{\mathrm{train}}(\boldsymbol\theta)
    =
    \sum_{\alpha\in\mathcal A}
    w_\alpha\,\mathcal L_\alpha(\boldsymbol\theta),
    \label{eq:training_loss}
\end{equation}
where \(\boldsymbol\theta\) denotes the trainable model parameters, \(\mathcal A\) is the set of loss contributions, and \(w_\alpha\) controls the weight of each contribution. The individual terms \(\mathcal L_\alpha\) describe errors in the selected reference quantities or regularization penalties and are defined below.

The reference-data loss contributions have the general form
\begin{equation}
    \mathcal L_\alpha(\boldsymbol\theta)
    =
    \frac{1}{Z_\alpha}
    \sum_{n}
    c_{n,\alpha}
    \left\|
        \widehat{\mathbf y}_{n,\alpha}(\boldsymbol\theta)
        -\mathbf y_{n,\alpha}^{\mathrm{DFT}}
    \right\|_2^2,
    \label{eq:general_data_loss}
\end{equation}
where $\widehat{\mathbf y}_{n,\alpha}$ is the prediction of the model for property $\alpha$ and structure n, while $\mathbf y_{n,\alpha}^{\mathrm{DFT}}$ is the DFT training target.
$c_{n,\alpha}$ is a structure-dependent normalization factor, e.g., that actually the energy per atom is compared, while $Z_\alpha$ is a global normalization considering the number of atoms.
The training quantities and normalization factors can be found in Table~S1.
$M$ is the number of structures in the database, $N_n$ is the number of atoms in configuration $n$ and $N_\text{atoms}$ is the total number of atoms in the database.
$s\in\{\mathrm{GS},V\}$ distinguishes the ground state at
$\mathbf V=\mathbf 0$ from the state obtained with fixed applied
potentials $\mathbf V$.

Besides the regular losses, we introduce a regularizer. It acts only on the
bond-softness head of Eq.~\eqref{eq:sij}, with the goal of pushing it toward
physically expected behavior. The regularization term is a weighted sum of
individual penalties,
\begin{equation}
  \mathcal R(\boldsymbol\theta) =\sum_{r} w_r\,\mathcal R_r .
  \label{eq:reg}
\end{equation}

First, we assume that bonds of the same type $\tau$, defined by the elements and
oxidation states of the two partners, in general have a similar softness,
which changes slightly with the environment. To enforce this, we penalize
the deviation of each bond's softness $s_{ij}$ from its pair baseline, i.e.,
Eq.~\eqref{eq:sij} without the environment correction $\delta c_{ij,k}$,
\begin{multline}
  \mathcal R_{\mathrm{env}}=\frac{1}{2\sigma_{\log}^2N_{\mathrm b}}\\
  \times\sum_{(ij)}\ln^2\frac{{\overbrace{\textstyle\sum_k\mathrm{softplus}
       \bigl(c_{\tau k}+\delta c_{ij,k}\bigr)\,G_k(d_{ij})}^{s_{ij}}}
       +s_{\mathrm{floor}}}
      {\textstyle\sum_k\mathrm{softplus}\bigl(c_{\tau k}\bigr)\,G_k(d_{ij})
       +s_{\mathrm{floor}}} ,
  \label{eq:reg_env}
\end{multline}
where the sum runs over all $N_{\mathrm b}$ bonds in the training set and
$\sigma_{\log}$ sets how large a deviation is tolerated. The logarithm is
important because the bond softness decays over orders of magnitude.
The small floor $s_{\mathrm{floor}}$ keeps it
finite where both values become negligible, e.g., near the cutoff.
A second measure against uncontrolled fluctuations of the bond softness is an
L2 regularization of the weights $\theta_n$ of the MLP that predicts the
deviation from the baseline,
\begin{equation}
  \mathcal R_{\mathrm{MLP}}=\frac{1}{N_\theta}\sum_{n=1}^{N_\theta}\theta_n^2 ,
  \label{eq:reg_mlp}
\end{equation}
where $N_\theta$ is the number of weights.

Second, we assume that the softness of a bond type decays smoothly with
distance. The two remaining regularizations push the model toward a smooth,
approximately exponential decay. Both act only on the pair table. The first
is a curvature penalty given by
\begin{equation}
  \mathcal R_{\mathrm{curv}}=\frac{1}{\Delta r^4}\sum_{\tau,k}\omega_{\tau k}\ln^2
    \frac{\mathrm{softplus}(c_{\tau,k+1})\,/\,\mathrm{softplus}(c_{\tau k})}
         {\mathrm{softplus}(c_{\tau k})\,/\,\mathrm{softplus}(c_{\tau,k-1})} ,
  \label{eq:reg_curv}
\end{equation}
which pushes the prefactors $\mathrm{softplus}(c_{\tau k})$ of the Gaussians to
all have the same ratio to their neighbors, leading to a smooth, approximately
exponential profile. In addition, the bond softness should decay, which we
enforce with
\begin{equation}
  \mathcal R_{\mathrm{decay}}=\sum_{\tau,k}\omega_{\tau k}\max\Bigl(0,
    \frac{1}{\Delta r}\ln\frac{\mathrm{softplus}(c_{\tau,k+1})}
                              {\mathrm{softplus}(c_{\tau k})}
    +\gamma_{\min}\Bigr)^2.
  \label{eq:reg_decay}
\end{equation}
This penalizes all sections of the profile that decay more slowly than
$e^{-\gamma_{\min}r}$ or grow with distance. We chose a small value,
$\gamma_{\min}=\SI{0.2}{\reciprocalangstrom}$, which over the cutoff of \SI{6}{\angstrom} requires
only a decay by a factor of about three, so that the actual decay rate is determined by
the training data. The sums run over all bond types
$\tau$ and over the centers for which the expression is defined, $\Delta r$ is the spacing
between neighboring centers, and the weights
$\omega_{\tau k}\propto N_\tau\,(r_k/r_{\mathrm{cut}})^4$, normalized to sum to
one, make both penalties strongest for frequent bond types and near the cutoff.

\section{Computational details}

In this section, we first describe the DFT calculations, the training databases, and the training procedure for both systems. We then give the settings of the screening tests, the Born effective charges, and the MD simulations of the copper--water interfaces and the solvated iron ions. AI coding assistants were used to assist with writing and debugging the implementation and analysis scripts, as detailed in the AI Use Disclosure.

\subsection{DFT calculations and databases}
\label{ssec:dft_data}

\subsubsection{\texorpdfstring{Fe--Cl--H$_2$O}{Fe-Cl-H2O}}

The Fe--Cl--H$_2$O database contains three types of periodic boxes. The single-ion boxes contain one FeCl$_2$ or FeCl$_3$ unit, that is, one \FeII{} or \FeIII{} ion with two or three Cl$^-$ counterions, in 128 water molecules. The mixed-valence Fe$_2$Cl$_5$ boxes contain one \FeII{} ion, one \FeIII{} ion, and five Cl$^-$ ions in 160 water molecules. The third type are pure water boxes with 64 molecules. All reference data were computed with GPAW~\cite{mortensenRealspaceGridImplementation2005,enkovaaraElectronicStructureCalculations2010} in the real-space finite-difference mode with a grid spacing of \SI{0.2}{\angstrom} and a Fermi--Dirac smearing of \SI{0.05}{\electronvolt} using the spin-polarized LAK meta-GGA functional~\cite{lebedaBalancingContributionsGradient2024}. In test calculations on FeCl$_2$ and FeCl$_3$ in water, LAK distinguished the \FeII and \FeIII states more clearly than PBE~\cite{perdewGeneralizedGradientApproximation1996} and r2SCAN~\cite{furnessAccurateNumericallyEfficient2020}, in both atomic charges and magnetic moments. To keep each Fe ion in its assigned oxidation state, we constrained the magnetic moment of each Fe complex with a modified version of the constrained DFT implementation of GPAW~\cite{melanderImplementationConstrainedDFT2016}. Each Fe ion forms a complex with its first coordination shell, which in most structures consists of six water molecules. The region of a complex contains the Fe atom, its six nearest O or Cl atoms and the two nearest H atoms of each water ligand, and it is defined with the Hirshfeld-type partitioning described below. The moment was constrained to \SI{4}{\bohrmagneton} for \FeII{} and to \SI{5}{\bohrmagneton} for \FeIII{}. The total magnetic moment of each box was fixed to the sum of the constrained moments of its Fe ions, so the two Fe moments in the Fe$_2$Cl$_5$ boxes are parallel. In the ground-state calculations, the Lagrange multipliers of the spin constraints were optimized until all moments were within \SI{0.01}{\bohrmagneton} of their targets. In the mixed-valence Fe$_2$Cl$_5$ boxes, each geometry was computed twice with the oxidation states of the two Fe ions swapped. The pure water boxes described below were computed without spin polarization.

Starting from the converged ground-state wave function of each reference
calculation, we performed calculations with fixed local external potentials,
using the constrained DFT implementation of GPAW~\cite{melanderImplementationConstrainedDFT2016} with fixed Lagrange
multipliers. The potentials were drawn uniformly from \SIrange{-1}{1}{\electronvolt} and
applied to every atom. The Lagrange multipliers of the spin constraints were kept fixed at their ground-state values. The external potentials were applied in regions defined by a Hirshfeld-type
partitioning with normalized atom-centered Gaussians weighted by the atomic number (widths
$\sigma_\mathrm{H}=0.564$, $\sigma_\mathrm{O}=0.526$, $\sigma_\mathrm{Fe}=0.424$
and $\sigma_\mathrm{Cl}=\SI{0.600}{\angstrom}$, cutoff \SI{3.18}{\angstrom}). The widths were fitted to
reproduce the DDEC6 charges~\cite{manzIntroducingDDEC6Atomic2016} of an FeCl$_2$ and an FeCl$_3$ test structure. The
same partitioning was used to obtain the atomic charges.
We performed 15 such calculations per ground-state calculation.
The random potential patterns were generated with a seed tied to the structure and the
calculation index, so each structure has its own patterns. Because the spin multipliers are fixed,
the Fe moments can deviate slightly from their targets in these calculations. We discarded the
perturbed calculations in which a moment deviated by more than \SI{0.2}{\bohrmagneton} from its target.

The structures were sampled in seven batches (Table~S2).
The first three batches come from MD simulations at 350 and \SI{500}{\kelvin} with the
GRACE-2L-SMAX-medium foundation model~\cite{lysogorskiyGraphAtomicCluster2026,bochkarevExploringExtremesAtomic2026}
and with fine-tuned versions of GRACE-2L-SMAX-OMAT-medium.
Batches 4--6 were sampled at \SI{300}{\kelvin} in three rounds with GRACE-ACKS2 models,
each trained on all data available at that point.
These simulations were stopped after \SI{25}{\pico\second} or as soon as the model became unstable.
From each simulation, we added the last snapshot, which often precedes a failure of the model,
and in batches 4 and 6 also an intermediate one.
Batch 7 samples densities between 0.8 and \SI{1.5}{\gram\per\cubic\centi\meter}.
For this batch, we rescaled structures of batches 1--6 to eight densities in this range and ran
\SI{30}{\pico\second} NVT simulations at \SI{500}{\kelvin} with eight GRACE-ACKS2 models, which were
trained on batches 1--6 with different random seeds.
We added the snapshots after 10, 20, and \SI{30}{\pico\second} and, for simulations that failed earlier,
the last snapshot before the failure.
To sample each oxidation state also in the hydration shell of the other, we modified
FeCl$_3$ and FeCl$_2$ boxes from the batches above.
For the FeCl$_3$ boxes, we removed the Cl ion farthest from the Fe ion and relabeled the Fe ion as \FeII{}.
If the ground state of such a box did not converge, we instead placed a water molecule at the position
of the removed Cl ion.
For the FeCl$_2$ boxes, we replaced a water molecule at least \SI{6}{\angstrom} away from the Fe ion
with a Cl ion and relabeled the Fe ion as \FeIII{}.
We modified 150 boxes of each type, of which 85 FeCl$_3$ and 146 FeCl$_2$ boxes converged.
All boxes remain neutral.
Finally, we added the 500 water boxes with 64 molecules and the lowest energies from the database
of Ref.~\citenum{chengInitioThermodynamicsLiquid2019}.
We excluded 38 of them, in which an H atom has no O atom within \SI{1.25}{\angstrom}.
In total, the database contains 1690 structures with 1832 ground-state and \num{26837} perturbed calculations.
Each Fe$_2$Cl$_5$ structure contributes up to two ground-state calculations, one per assignment of the oxidation states.
The sampling is described in detail in Sec.~S1 of the Supplementary Information.

\subsubsection{\texorpdfstring{Cu--H$_2$O}{Cu-H2O}}

The Cu--H$_2$O database contains bulk water, bulk copper, copper slabs, and copper--water interfaces with flat and rough copper surfaces. It is based on the database of Ref.~\citenum{erhardHowRealisticAre2026}, which in turn combines two earlier databases from Refs.~\citenum{schorghuberFlatSteppedActive2025} and~\citenum{chengInitioThermodynamicsLiquid2019}.
However, we removed all pure copper structures from it because a bug in GPAW leads to a much coarser real-space grid in rhombohedral fcc cells.
Accordingly, we replaced the bulk structures with cubic fcc Cu cells and supercells of size $1\times1\times1$ (30 structures), $2\times2\times2$ (60 structures), and $3\times3\times3$ (10 structures).
Each cell was randomly strained by up to $\pm$\SI{10}{\percent} along each axis and sheared by up to $\pm$\SI{1}{\percent}, and the atoms were then rattled with a standard deviation of \SI{0.02}{\angstrom}.
We replaced the slabs with 240 pure copper slabs of the (100), (110), (111), and (211) surfaces.
They have 7 to 11 layers, come in $1\times1$, $2\times2$, and $3\times3$ lateral supercells (20 structures each) and have \SI{20}{\angstrom} of vacuum.
They were distorted in the same way, except that strain and shear were applied only within the surface plane, leaving the vacuum axis unchanged.

We recalculated all structures with GPAW using the RPBE functional and D3 dispersion corrections with zero damping~\cite{hammerImprovedAdsorptionEnergetics1999,grimmeConsistentAccurateInitio2010}, as in Ref.~\citenum{erhardHowRealisticAre2026}.
All calculations were performed in finite-difference mode with a grid spacing of \SI{0.2}{\angstrom}, spin polarization, and Fermi--Dirac smearing of \SI{0.05}{\electronvolt}.
The Brillouin zone was sampled with $\Gamma$-centered $k$-point grids with a spacing of at most \SI{0.26}{\reciprocalangstrom}. For pure water, only the $\Gamma$ point was used, and for slabs and interfaces, a single $k$-point was used along the surface normal.
The composition of the database is given in Table~S3.
As in the Fe--Cl--H$_2$O calculations, the external potentials were applied in regions defined by a
Hirshfeld-type partitioning with atom-centered Gaussians (widths $\sigma_\mathrm{H}=0.186$,
$\sigma_\mathrm{O}=0.290$ and $\sigma_\mathrm{Cu}=\SI{0.318}{\angstrom}$, cutoff \SI{3.18}{\angstrom}), which were likewise
fitted to reproduce DDEC6 charges, here of copper--water interfaces. The same partitioning was used to obtain the atomic charges.
For each structure, we performed 10 perturbed calculations in which random external potentials, drawn uniformly from \SIrange{-10}{10}{\electronvolt}, were applied to every atom except one randomly chosen atom.
At fixed geometry, the ACKS2 charges respond linearly to the applied potentials. Single-atom scans show that the DFT charge response of water is linear up to about \SI{5}{\electronvolt} and only weakly nonlinear up to \SI{10}{\electronvolt}, whereas that of a Cu atom remains linear over the full range.
For bulk water, bulk copper, and the flat copper--water interfaces, we performed 10 further random calculations with potentials drawn from \SIrange{-2}{2}{\electronvolt}.
Additionally, we applied periodic perturbations given by cosine-shaped potentials with an amplitude of \SI{0.5}{\electronvolt} and 1 to 4 periods per cell length along the $a$ and $c$ axes.
This gives 8 periodic perturbations for each bulk water, bulk copper, and flat copper--water structure.
For the copper slabs, only the surface normal was used for periodic perturbations, giving 4 per structure.
For the rough interfaces, only random perturbations were applied.

\subsection{Training procedure}

The Cu--H$_2$O and Fe--Cl--H$_2$O models both use a single-layer GRACE model with a cutoff of \SI{6}{\angstrom}. All hyperparameters are listed in Table~S4.
We split the data by geometry into training, validation, and test sets (80/10/\SI{10}{\percent}),
so that each ground-state calculation and its perturbed calculations always belong to the same set.
Each perturbed calculation has the same atomic positions as its ground state, so a random split
would put the same geometry into both the training and test sets.
Within each set, batches group perturbed states with their ground state because the loss
compares each perturbed state with its own ground state.
Each batch contains 8 (Cu--H$_2$O) or 2 (Fe--Cl--H$_2$O) units, each consisting of
one ground state and up to 10 or 15 of its perturbed states.
A ground state with more perturbed states is therefore split into several units,
which can end up in different batches.
We use the Adam optimizer with an exponential moving average of the parameters (momentum 0.99).
During training, the forces follow from automatic differentiation through the solution of the ACKS2 system.
Both models are trained in stages, in which only parts of the model are optimized and the
loss weights differ (Tables~S5 and~S6).
For Cu--H$_2$O, the short-range model is first fitted to the ground-state data alone,
then only the ACKS2 readouts are fitted to the charges, Fermi levels, and the response to the
applied potentials, and finally all parameters are refined together.
For Fe--Cl--H$_2$O, the ACKS2 part is fitted first.
The final model is the one with the lowest validation loss in the last stage.
For comparison, we trained purely local single-layer GRACE models with comparable settings on the ground-state energies and forces of both databases.
In the local Fe--Cl--H$_2$O model, \FeIII{} is treated as a separate element, so that the two oxidation states have different potential energy surfaces.
Finally, we trained a GRACE-QEq model on the Cu--H$_2$O data with comparable settings.
It predicts electronegativities and hardnesses from the GRACE descriptors and obtains the charges
by charge equilibration, i.e., without the bond softness of ACKS2.

\subsection{Screening tests}
\label{ssec:sim_screening}

To test the electronic screening, we applied a homogeneous electric field of \SI{\pm0.05}{\volt\per\angstrom}
perpendicular to a Cu(111) slab of 10 layers with 12 atoms each and to a 23-\si{\angstrom}-thick film
of 64 water molecules. The copper slab is separated from its periodic images by \SI{30}{\angstrom} of vacuum, and the water film by \SI{42.5}{\angstrom}.
The atomic positions were kept fixed, so that only the electronic response is probed.
The DFT reference calculations were performed with GPAW using the same settings as for the
Cu--H$_2$O training data, together with a dipole-layer correction along the surface normal.
In ACKS2, the field enters as the external potential energy $-E_{\mathrm{ext}}\sum_i Q_i z_i$
of the atomic charges, and the slab correction~\cite{yehEwaldSummationSystems1999} is applied as in the MD simulations.
All ACKS2 results were obtained with the Cu--H$_2$O model.
For ACKS2, the planar-averaged electrostatic potential is obtained by spreading each atomic charge
as a Gaussian of width $\sigma_i$, averaging over planes parallel to the surface, and integrating
Poisson's equation along the surface normal.

\subsection{Born effective charges}
\label{ssec:sim_bec}

We computed the Born effective charges of 100 configurations of liquid water from
Ref.~\citenum{schmiedmayerDerivativeLearningTensorial2024}, each containing 64 molecules in a
cubic cell with an edge length of \SI{12.43}{\angstrom}, for which DFT reference values are available.
With the Cu--H$_2$O model, we obtain $Z^*$ by
automatic differentiation of the cell dipole with respect to the atomic positions
(Appendix~\ref{apx:born_effective}).

\subsection{Electrified copper--water interfaces}
\label{ssec:sim_cu}

All MD simulations with GRACE-ACKS2 were performed with ASE~\cite{larsenAtomicSimulationEnvironment2017}.
We solve for \(\mathbf{U}\) iteratively with a preconditioned conjugate-gradient method in double precision (relative tolerance \(10^{-8}\)), evaluate the reciprocal-space part with smooth particle-mesh Ewald~\cite{essmannSmoothParticleMesh1995}, and correct for the vacuum region of slab cells~\cite{yehEwaldSummationSystems1999}.
Because \(E_{\mathrm{ACKS2}}\) is stationary at the solution, the forces follow from its derivative at fixed \(\Delta\mathbf{Q}\) and \(\mathbf{U}\).
The simulation cell contains two Cu(111) slabs of 12 layers with 64 atoms each. On one side,
they are separated by a film of 512 water molecules (about \SI{48}{\angstrom} thick), and on the other side,
across the periodic boundary, by about \SI{87}{\angstrom} of vacuum. In total, the cell contains 3072 atoms
and has a cross section of \SI{20.75}{\angstrom}~$\times$~\SI{17.97}{\angstrom} (\SI{373}{\angstrom\squared}).
We control the voltage with the thermopotentiostat of Dei\ss enbeck \emph{et al.}~\cite{deissenbeckDielectricPropertiesNanoconfined2021,deissenbeckDielectricPropertiesNanoconfined2023}
(bare capacitance $C_0=\SI{0.0425}{\elementarycharge\per\volt}$, time constant $\tau_\Phi=\SI{100}{\femto\second}$)
and thermalize the nuclei with a separate Langevin thermostat at \SI{300}{\kelvin} (friction \SI{0.01}{\reciprocalfemtosecond}).
The thermopotentiostat acts only on the circuit charge $q_{\mathrm{ext}}$, which couples to the
nuclear motion only through dipole-active modes, so any weakly coupled modes would otherwise
equilibrate slowly.
For each voltage between \num{-1.5} and \SI{+1.5}{\volt} in steps of \SI{0.25}{\volt}, we ran \SI{500}{\pico\second} with a time step
of \SI{0.5}{\femto\second} and saved a frame every \SI{400}{\femto\second}. The first \SI{20}{\pico\second} were used for equilibration and are
not included in the analysis.
The electrostatic potential profiles are obtained as for the screening tests
(Sec.~\ref{ssec:sim_screening}). Before averaging, each frame is aligned at the
water-facing surface plane of the left electrode.

\subsection{Solvated iron ions}
\label{ssec:sim_fe}

We performed all MD simulations in the NVT ensemble at \SI{300}{\kelvin} with a time step of \SI{0.5}{\femto\second}.
We simulated three systems. The cells with a single iron ion contain FeCl$_2$ or FeCl$_3$ and 150 water molecules
(453 and 454 atoms, cubic cells with an edge length of about \SI{15.8}{\angstrom}). The mixed-valence cell
contains one \FeII{}, one \FeIII{}, five Cl$^-$ ions, and 679 water molecules (2044 atoms, a cubic cell with an edge length of \SI{25.87}{\angstrom}).
All cells have a density of \SI{1.2}{\gram\per\cubic\centi\meter}.
This density is higher than the experimental density of the simulated solutions, which lies between 1.02 and \SI{1.04}{\gram\per\cubic\centi\meter}~\cite{laliberteModelCalculatingHeat2009}.
In NPT simulations at \SI{1}{\bar}, all potentials we trained on the LAK data, local GRACE models as well as GRACE-ACKS2, converge to densities of 1.25 to \SI{1.3}{\gram\per\cubic\centi\meter}, indicating that LAK substantially overestimates the density of water.
At fixed lower densities such as \SI{1.1}{\gram\per\cubic\centi\meter}, pores formed in the liquid, which is why we performed the NVT simulations at \SI{1.2}{\gram\per\cubic\centi\meter}.
The single-ion cells were run with a Nos\'e--Hoover chain thermostat and the mixed-valence cell with the stochastic velocity rescaling thermostat of Bussi et al.~\cite{bussiCanonicalSamplingVelocity2007}, both with a time constant of \SI{100}{\femto\second}.
For each single-ion cell, we ran three simulations of \SI{50}{\pico\second}; the first \SI{10}{\pico\second} of each were used for equilibration.
In the mixed-valence cell, a harmonic restraint first moved the two Fe ions within \SI{3}{\pico\second} to the target separation $R$ along the body diagonal of the cell, after which both ions were kept fixed.
For $\lambda(R)$, we ran four simulations in each end state at every separation, each with \SI{10}{\pico\second} of equilibration and \SI{40}{\pico\second} of production.
Each window of the thermodynamic integration was equilibrated for \SI{10}{\pico\second}, followed by
\SI{100}{\pico\second} of production.
The smooth overlap of atomic positions (SOAP) vectors~\cite{bartokRepresentingChemicalEnvironments2013} were computed with DScribe~\cite{himanenDScribeLibraryDescriptors2020} using a cutoff of \SI{3.0}{\angstrom}, $n_\mathrm{max}=6$ and
$l_\mathrm{max}=3$ from frames \SI{25}{\femto\second} apart in the single-ion cells and \SI{100}{\femto\second} apart in the mixed-valence cell.

\section{Results and Discussion}

In this section, we first validate the model on its fitting targets and then test whether it
reproduces the qualitatively different screening of metals and insulators. Finally, we apply it
to two different problems: electrified copper--water interfaces, and \FeII{} and \FeIII{}
ions solvated in water.

\subsection{Validation}

\begin{figure*}
    \centering
    \includegraphics[width=1.0\textwidth]{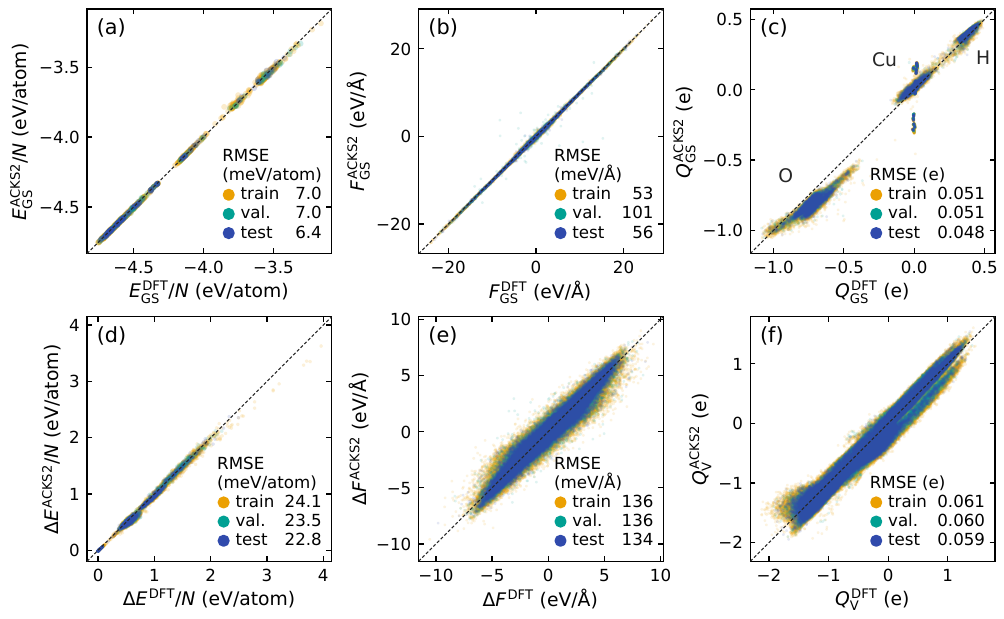}
    \caption{Scatter plots of properties predicted by the GRACE-ACKS2 model for the Cu--H$_2$O database. (a--c) Ground-state energy per atom, forces, and charges predicted by the model versus the DFT targets. Charges are determined by Gaussian Hirshfeld weight functions. (d, e) Energy and force differences between a state with applied atomic potentials and the corresponding ground state. (f) Predicted versus DFT charges for the states with applied atomic potentials. Training, validation, and test data are shown in orange, turquoise, and blue; the RMSE of each set is given in the panels.}
    \label{fig:scatter_cuwater}
\end{figure*}

\begin{figure*}
    \centering
    \includegraphics[width=1.0\linewidth]{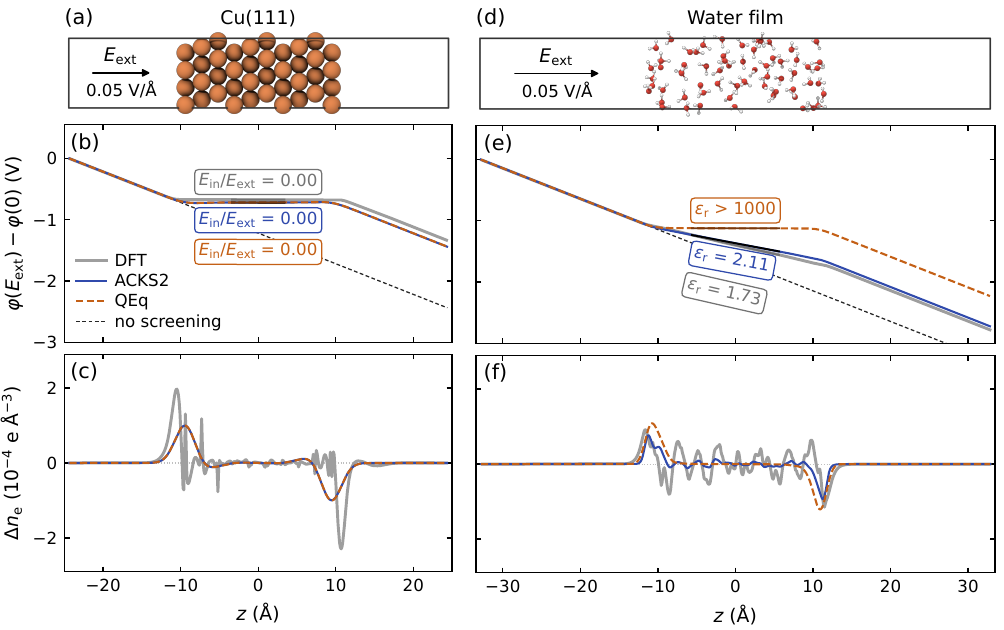}
    \caption{Response of a Cu(111) slab (left) and a frozen water film (right) to a
uniform external electric field $E_\mathrm{ext} = \SI{0.05}{\volt\per\angstrom}$
along $z$, calculated with DFT (gray), GRACE-ACKS2 (blue), and GRACE-QEq (orange, dashed).
(a, d)~Simulation cells; the arrow marks the direction of $E_\mathrm{ext}$.
(b, e)~Change of the planar-averaged electrostatic potential,
$\varphi(E_\mathrm{ext}) - \varphi(0)$, set to zero in the vacuum at the left
cell edge. The thin black dashed line is the potential of the external field alone, without
screening. The straight lines are linear fits over the slab interior (more than
\SI{6}{\angstrom} from either surface); their slope gives the field remaining
inside the slab, $E_\mathrm{in}$. The metal screens the field completely
($E_\mathrm{in}/E_\mathrm{ext} = 0.00$). In GRACE-QEq, this also holds for the water film.
For water, the relative permittivity
follows as $\varepsilon_\mathrm{r} = E_\mathrm{ext}/E_\mathrm{in}$; since the
nuclei are fixed, this is the electronic (high-frequency) permittivity.
(c, f)~Change of the planar-averaged electron density,
$\Delta n_\mathrm{e} = n_\mathrm{e}(E_\mathrm{ext}) - n_\mathrm{e}(0)$. For
both models, it is obtained from the atomic charges, each spread as a Gaussian.
$z = 0$ is the midplane of each slab.}
\label{fig:screening}
\end{figure*}

The most basic test of the model is the comparison of its predictions with the fitting
targets. For the Cu--H$_2$O database, this comparison is shown in
Fig.~\ref{fig:scatter_cuwater}. For the ground-state energies and forces
[Figs.~\ref{fig:scatter_cuwater}(a) and~\ref{fig:scatter_cuwater}(b)], the accuracy is similar to that of a purely local
GRACE fit, with test root-mean-square errors (RMSEs) of \SI{6.4}{meV/atom} and \SI{56}{\milli\electronvolt\per\angstrom} for GRACE-ACKS2 compared with \SI{5.7}{meV/atom} and \SI{56}{\milli\electronvolt\per\angstrom} for a purely local GRACE fit.
The higher force RMSE of the validation set (\SI{101}{\milli\electronvolt\per\angstrom},
compared with 53 and \SI{56}{\milli\electronvolt\per\angstrom} for the training and test sets) stems mainly from two
water structures with unusually close oxygen atoms. Without these structures, it drops to \SI{64}{\milli\electronvolt\per\angstrom}.

Figure~\ref{fig:scatter_cuwater}(c) shows the atomic charges. Although the charges were not a
main fitting target and enter the loss only with small weights, which push the model toward
physically sensible charges, most of them are well reproduced. The exceptions are copper
atoms with DFT charges close to zero, for which GRACE-ACKS2 predicts clearly
positive or negative charges. All of these atoms belong to pure copper slabs in vacuum. The
atoms of the surface layer are negatively charged ($-0.18$ to $-0.28\,e$) and those of the
first subsurface layer are positively charged ($+0.14$ to $+0.19\,e$), whereas copper atoms in
the bulk or at the interface with water are reproduced well. We attribute this to the
monopole nature of the model. In DFT, part of the electron density spills out of the surface into the vacuum, which creates a surface dipole. The charge partitioning assigns this density to the surface atoms
it originates from, so their charges stay close to zero and the surface dipole is contained
mostly in their atomic dipoles. A monopole model cannot represent atomic dipoles and instead
imitates the surface dipole with a bilayer of opposite charges.
We expect that including atomic dipoles in the fit
will remove this artifact.

Figures~\ref{fig:scatter_cuwater}(d)--\ref{fig:scatter_cuwater}(f) show the response to the applied atomic potentials.
Since the potentials of up to \SI{\pm10}{\electronvolt} strongly redistribute the charge, the changes in
energy, forces, and charges span a wide range. The model reproduces them with test RMSEs of
\SI{22.8}{meV/atom} for the energy change, \SI{134}{\milli\electronvolt\per\angstrom} for the force change and \SI{0.059}{\elementarycharge} for
the charges. This corresponds to \SI{6}{\percent}, \SI{19}{\percent}, and \SI{14}{\percent} of the standard deviation of the DFT
values, where for the charges we compare the induced charge $Q_V-Q_{\mathrm{GS}}$.

Figure~S1 shows the Fermi levels of the ground states and the
perturbed states. Overall, the model follows the DFT values with test RMSEs of about \SI{0.5}{\electronvolt}, but the scatter differs between
systems. In the ground states, the Fermi levels of copper slabs and copper--water interfaces
are reproduced best, whereas those of pure water and
of the few bulk copper cells are noisier. For water, this is presumably because the
Fermi level lies within the large band gap and is therefore poorly defined. In the perturbed
states, the errors are more similar across systems.

Figure~S2 shows the same scatter plots for the
Fe--Cl--H$_2$O system. Here, the perturbations change the energies, forces, and charges much
less than in the Cu--H$_2$O system, and the absolute
errors are correspondingly lower. This is also related to the smaller maximum potential of \SI{1}{\electronvolt} compared with \SI{10}{\electronvolt}.
Relative to these small changes, however, the errors
remain considerable, in particular for the energy differences, whose RMSE of \SI{0.064}{meV/atom}
is about \SI{45}{\percent} of the spread of the DFT values. Moreover, no Fermi levels could be used for
this system. The reason for this is that the calculations with fixed magnetic moments, which we used to enforce the
different spin states, yield a separate Fermi level for each spin channel.

Finally, we tested energy conservation and computational cost in NVE simulations of a copper--water interface (Fig.~S3). The total energy drifts by about \SI{0.3}{\micro\electronvolt}/atom per \si{\pico\second}, so that within \SI{1}{\nano\second} it changes by about \SI{1}{\percent} of the thermal energy $k_\mathrm{B}T$ at \SI{300}{\kelvin}. This drift is negligible, especially in simulations with a thermostat. One MD step of the 3072-atom cell takes about \SI{0.1}{\second} on a single NVIDIA RTX 4070 with \SI{12}{GB} of memory. On the same GPU, we can simulate cells with up to 12288 atoms. The time per atom rises from \SI{32}{\micro\second} for 3072 atoms to \SI{51}{\micro\second} for 12288 atoms.

\subsection{Metallic and dielectric screening}

QEq-type models describe every material as a metal, whereas ACKS2 should also describe
insulators without losing the metallic response. We test this in Fig.~\ref{fig:screening}, which
shows the response of a Cu(111) slab and of a water film to a homogeneous external electric field.
For copper, DFT, GRACE-ACKS2, and a GRACE-QEq model trained on the same data all screen the
external field completely, so that the field inside the slab vanishes. GRACE-QEq and GRACE-ACKS2
give almost identical potentials and induced charges. In DFT, however, the screening charge lies further outside the surface
layer. Since GRACE-ACKS2 and GRACE-QEq represent the charge only by atom-centered monopoles, they
place the screening charge on the first two atomic layers, whereas in DFT the electron density that spills
out of the surface into the vacuum screens the field.

The right side of Fig.~\ref{fig:screening} shows the water film. Since the atomic positions are
fixed, only the electronic response to the field is probed. In contrast to copper, the field is
not screened completely in DFT and GRACE-ACKS2, and a finite field remains inside the film, showing that GRACE-ACKS2 properly captures the dielectric response of water.
Conversely, GRACE-QEq screens the field completely, as in a metal.
From the remaining field, we obtain an
electronic permittivity of $\varepsilon_\mathrm{r}=1.73$ in DFT and 2.11 in GRACE-ACKS2, i.e., the
model screens the field somewhat too strongly. In both cases, the field induces surface charges,
which are much smaller than for copper. Inside the film, however, the charge redistribution is slightly
more pronounced in DFT than in GRACE-ACKS2. Due to the monopole nature of the model, it can
shift charge between atoms but misses the polarization within each atom. Yet in DFT, this
polarization causes most of the oscillations of $\Delta n_\mathrm{e}$.

\subsection{Born effective charges}

\begin{figure}
    \centering
    \includegraphics[width=1.0\linewidth]{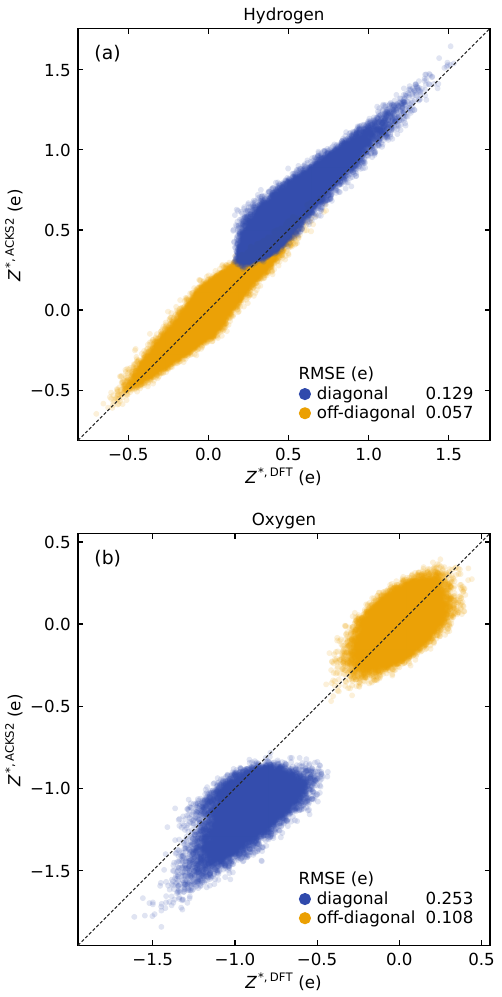}
    \caption{Born effective charges of (a) hydrogen and (b) oxygen in liquid water predicted by
the GRACE-ACKS2 model against DFT values from Ref.~\citenum{schmiedmayerDerivativeLearningTensorial2024},
with diagonal (blue) and off-diagonal (orange) tensor components. The reference values were
calculated with VASP and our training data with GPAW, both with the RPBE functional.}
    \label{fig:borncharges}
\end{figure}

\begin{figure*}
    \centering
    \includegraphics[width=1.0\linewidth]{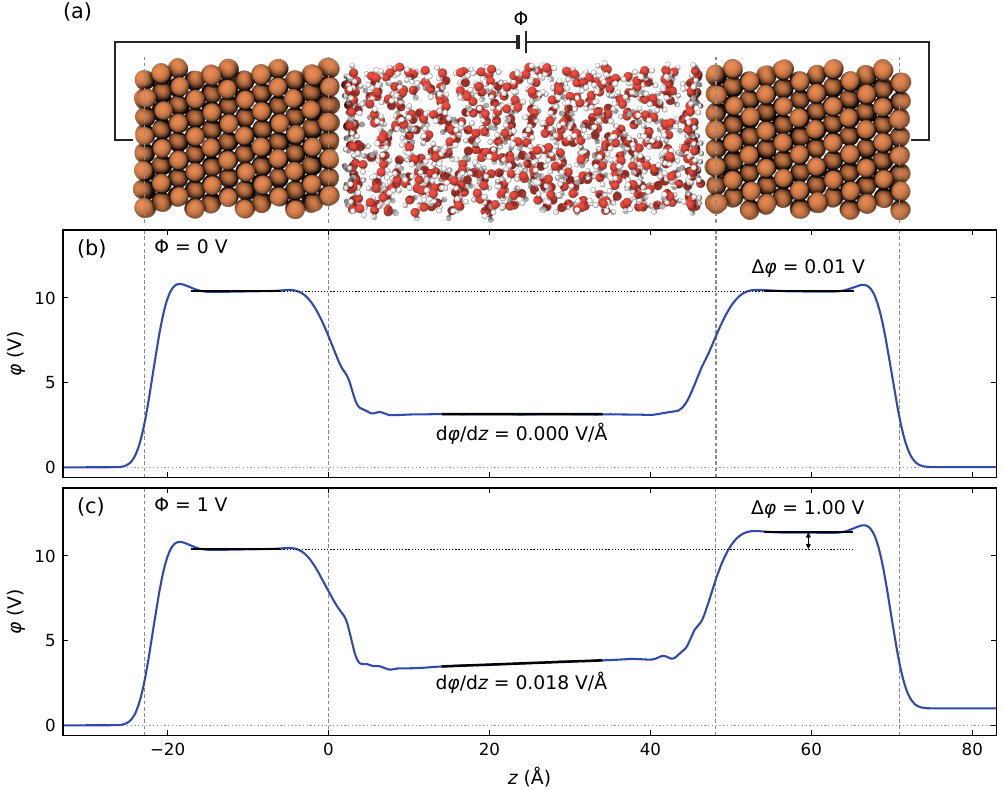}
    \caption{MD of a water film between two Cu electrodes connected by a wire.
(a) Setup: on one side the electrodes are separated by water, on the other side,
across the periodic boundary, by vacuum with a dipole correction.
(b) Time- and planar-averaged electrostatic potential at an applied voltage of
\SI{0}{\volt}: both Cu slabs are at the same potential.
(c) The same at \SI{1}{\volt}: the right slab lies \SI{1}{\volt} above the left one, and in the
middle of the water film the potential rises linearly, i.e., the water carries
a finite, constant electric field. Dashed lines mark the Cu surfaces; black
lines are the mean potential inside each slab and a linear fit in the water. }
    \label{fig:copper_water_potential}
\end{figure*}

Besides the screening, we test whether the model also yields a meaningful atomic response to
electric fields, as described by the Born effective charges. Figure~\ref{fig:borncharges} compares
them for liquid water structures from Ref.~\citenum{schmiedmayerDerivativeLearningTensorial2024}.
This is a particularly interesting test, because Born effective charges, unlike the Hirshfeld
charges and weight functions used for training, are uniquely defined for insulators.
The model reproduces the DFT Born effective charges well, with RMSEs of 0.13 and \SI{0.06}{\elementarycharge}
for the diagonal and off-diagonal components of hydrogen and 0.25 and \SI{0.11}{\elementarycharge} for oxygen.
The off-diagonal components are reproduced particularly well, whereas the diagonal components
show a small offset for hydrogen and a larger one for oxygen.
A small part of the deviation may arise from the different DFT code and pseudopotentials used in
Ref.~\citenum{schmiedmayerDerivativeLearningTensorial2024}. In test calculations for three
structures, however, the RMSE between GPAW and VASP was only \SI{0.006}{\elementarycharge}, much
smaller than the deviations found here. Another part of the deviation may arise from the weight functions used
for training, which are not uniquely defined. We expect, however, that most of the deviation is
due to the missing atomic dipoles in the model, and that including them would reduce the errors
considerably.

Overall, GRACE-ACKS2 describes metallic and dielectric screening within one model and yields
meaningful Born effective charges, which govern the atomic response to electric fields. In all
cases, however, quantitative deviations from DFT remain, which we attribute mainly to the missing
atomic dipoles. In the following, we show two practical examples in which the model can be
applied to electrochemical systems.

\subsection{Example 1: Electrified copper--water interfaces}

A highly relevant application of charged MLIPs is the modeling of electrified interfaces, which is essential, for example, for understanding electrocatalytic reactions.
One particularly important example is the interface between copper and water, which is central to the electrochemical reduction of CO$_2$~\cite{nitopiProgressPerspectivesElectrochemical2019}.
We simulated this interface with the setup shown in Fig.~\ref{fig:copper_water_potential}(a): two copper slabs are separated by water on one side and by vacuum with a dipole correction on the other.
The two slabs are connected by a wire through which the charge $q_\mathrm{ext}$ is transferred.
How the voltage is defined and controlled is described in Sec.~\ref{ssec:voltage} and Appendix~\ref{apx:voltage}, and the simulation details are given in Sec.~\ref{ssec:sim_cu}.

Using this cell, we performed MD simulations at applied voltages ranging from \num{-1.5} to \SI{+1.5}{\volt}.
As examples, Figs.~\ref{fig:copper_water_potential}(b) and~\ref{fig:copper_water_potential}(c) show the time-averaged electrostatic potential profiles of the cell at \SI{0}{\volt} and \SI{1}{\volt}.
The potential rises steeply from the vacuum into the copper slabs; this step is the surface-dipole contribution to the work function predicted by GRACE-ACKS2.
Without an applied voltage, the two slabs lie at the same potential within the noise of the MD simulation, whereas at \SI{1}{\volt} the right slab lies \SI{1}{\volt} above the left one.
At \SI{0}{\volt}, the potential in the interior of the water film is flat, whereas at \SI{1}{\volt} it rises linearly, which indicates a constant electric field across the water.
In the MD simulations, the voltage of Eq.~\eqref{eq:acks2_voltage} agrees with the voltage
obtained from the dipole correction: the averages of the 13 runs, one per voltage, differ by at most \SI{2}{\milli\volt}, and the
values of individual frames scatter by \SI{26}{\milli\volt} (Fig.~S4).

\begin{figure}
    \centering
    \includegraphics[width=1.0\linewidth]{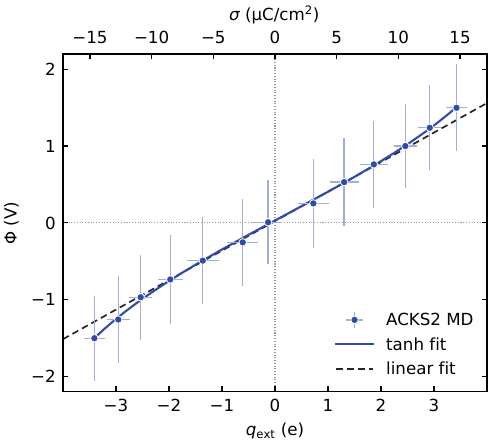}
    \caption{Applied voltage $\Phi$ against the charge $q_\mathrm{ext}$ transferred through the
external circuit in the MD simulations of the copper--water cell. The top axis gives the
corresponding surface charge density $\sigma$ of the right electrode. Points are run averages
after equilibration, and the bars show the standard deviation of the thermal fluctuations.
Solid line: tanh fit; dashed line: linear fit to the runs with $|\Phi|\leq\SI{0.5}{\volt}$.}
    \label{fig:charge_voltage}
\end{figure}

Figure~\ref{fig:charge_voltage} shows the charge transferred through the circuit as a function of
the applied voltage. Around \SI{0}{\volt}, the charge increases linearly with the voltage, with a
capacitance of \SI{11.2}{\micro\farad\per\centi\meter\squared} per electrode area. At larger voltages, the capacitance
decreases, and at \SI{\pm1.5}{\volt} the surface charge reaches about \SI{\pm15}{\micro\coulomb\per\centi\meter\squared}.
This capacitance belongs to the whole cell, i.e., to two interfaces in series with the water film.
Since the film contains no ions that could screen the field, the water acts as a pure dielectric,
and most of the voltage drops across the film. From the field in the interior of the film and the
electrode charge, we obtain a dielectric constant of about 70 for voltages up to \SI{1}{\volt}
(Fig.~S5), compared with the experimental value of 78 for bulk water. At larger voltages, it
decreases to about 57 at \SI{1.5}{\volt}.
The double-layer capacitance of the interfaces, in contrast, cannot be obtained directly.
In principle, it could be read off the interfacial potential drop in
Fig.~\ref{fig:copper_water_potential}(c), but this requires locating the boundary between the interface
and the bulk water, which is difficult to define. With ions in the solution, the field in the
bulk electrolyte would be screened, so that the voltage drops only across the two interfaces and
the double-layer capacitance follows directly. We leave such simulations for future work.

\begin{figure}
    \centering
    \includegraphics[width=1.0\linewidth]{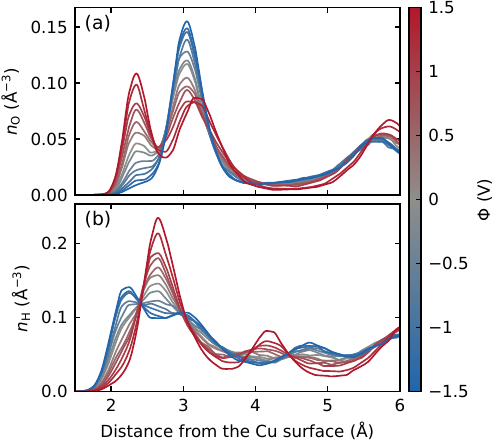}
    \caption{Number density of (a) oxygen and (b) hydrogen atoms as a function of the
distance from the Cu surface, averaged over the MD trajectories at different
applied voltages $\Phi$ (color). Shown is the electrode that is positively
charged for $\Phi > 0$.}
    \label{fig:copper_water_density}
\end{figure}

Since we performed MD simulations, we can investigate how the water reorients at the interface.
Figure~\ref{fig:copper_water_density} shows the time-averaged number densities of oxygen and hydrogen as a function of the distance from the surface of the right copper electrode for the different applied voltages.
For a strongly positively charged surface ($\Phi > 0$), Fig.~\ref{fig:copper_water_density}(a) shows a pronounced oxygen peak of chemisorbed water molecules, which becomes less distinct with decreasing voltage and finally disappears.
Hydrogen, shown in Fig.~\ref{fig:copper_water_density}(b), behaves in the opposite way: at positive voltages there is no hydrogen peak close to the surface, whereas at negative voltages, i.e., for a negatively charged electrode, a hydrogen peak appears at about \SI{2.2}{\angstrom}, as the water molecules turn their hydrogen atoms toward the surface.
This is the generally expected behavior, which GRACE-ACKS2 captures well. Since the model describes the electrostatics with
atomic monopoles only and neglects atomic dipoles, quantitative discrepancies with experiment
are still to be expected, and including them could further improve the description of the
interface.
We have also shown that we can simulate large systems (3072 atoms here), which opens the possibility of going beyond idealized interfaces to more complex ones, for example rough interfaces~\cite{erhardHowRealisticAre2026}, which are expected to represent real electrodes much more closely.

\subsection{Example 2: Solvated iron ions in water}

Not all electrochemical reactions are adiabatic.
In weakly coupled or nonadiabatic electron-transfer processes, such as outer-sphere redox reactions~\cite{henstridgeMarcusHushChidsey2012}, electron transfer across insulating or tunneling layers~\cite{chidsey1991free}, or small-polaron hopping in battery electrodes~\cite{gaoUnexpectedRoleElectronic2022}, the electronic state does not continuously follow the nuclear motion on a single adiabatic ground-state surface.
Instead, the electron remains localized while thermal fluctuations of the surrounding solvent or lattice drive the system toward configurations where the electron can transfer without a change in energy.
Such processes are well described by Marcus theory~\cite{marcusTheoryOxidationReductionReactions1956, marcusTheoryOxidationReductionReactions1957}, where the electron-transfer rate is given by
\begin{equation}
k_{\mathrm{ET}} = \nu_{n}\,\kappa_{\mathrm{el}}\,
\exp\!\left[-\frac{(\Delta G^{\circ}+\lambda)^{2}}{4\lambda k_{\mathrm{B}}T}\right].
\end{equation}
The barrier in the exponent follows from assuming parabolic diabatic free energy curves under linear response of the environment.
It is determined by the reorganization energy $\lambda$ and the driving force $\Delta G^{\circ}$, which may arise from different redox potentials, an applied electrode potential, or an electric field.
Here, $\lambda$ is the free-energy cost of rearranging the local coordination environment and surrounding solvent or lattice before the electron transfers.
The prefactor $\nu_{n}$ is the nuclear attempt frequency, and $\kappa_{\mathrm{el}}$ is the transmission coefficient, which approaches $1$ in the adiabatic limit and is much smaller than $1$ in the nonadiabatic regime, with a continuous transition between the two.
While calculating $\kappa_{\mathrm{el}}$ requires the electronic coupling between the two states, $\lambda$ is accessible from MD simulations, provided the model can describe the two localized charge states on separate diabatic potential energy surfaces at the same nuclear geometry.

In GRACE-ACKS2, such diabatic potential energy surfaces emerge naturally because the formal oxidation states enter the model as explicit inputs and reference charges.
We demonstrate this on the classic model system of Marcus theory, the self-exchange reaction between solvated \FeII{} and \FeIII{} ions in water,
\begin{equation}
    \mathrm{Fe}^{2+} + {}^{*}\mathrm{Fe}^{3+} \rightleftharpoons \mathrm{Fe}^{3+} + {}^{*}\mathrm{Fe}^{2+},
\end{equation}
where the asterisk marks the tracked iron ion and $\Delta G^{\circ} = 0$, so that the barrier reduces to $\lambda/4$.
This system poses a significant challenge for MLIPs, because the same element occurs in two oxidation states with similar local environments but different behavior, and the two charge states also give rise to different long-range interactions.
Owing to the importance of this reaction, it has already been studied with a fourth-generation high-dimensional neural network potential (4G-HDNNP)~\cite{kocerMachineLearningPotentials2024}, which also inspired the systems studied here.
Because the 4G-HDNNP relies on QEq, it effectively follows a single adiabatic ground state in which the charges adapt instantaneously to the current geometry.
Consequently, \FeII{} and \FeIII{} in the same cell can only be distinguished through their local environments, and spontaneous switches of the oxidation states during MD were interpreted as electron transfer.
Alternatively, different oxidation states can be encoded explicitly as distinct species in a short-range MLIP~\cite{malicaTeachingOxidationStates2025}, which allows swapping oxidation states at fixed geometry but neglects long-range electrostatic and polarization effects.
In contrast, GRACE-ACKS2 distinguishes the two oxidation states explicitly while incorporating long-range electrostatics and electronic polarizability through ACKS2.
This allows us to calculate the reorganization energy of the solvation shells directly and yields the diabatic surfaces needed to describe nonadiabatic electron transfer, for example together with an electronic coupling $H_{\mathrm{AB}}$ in the Marcus rate expression or in surface hopping simulations.

\begin{figure}
    \centering
    \includegraphics[width=1.0\linewidth]{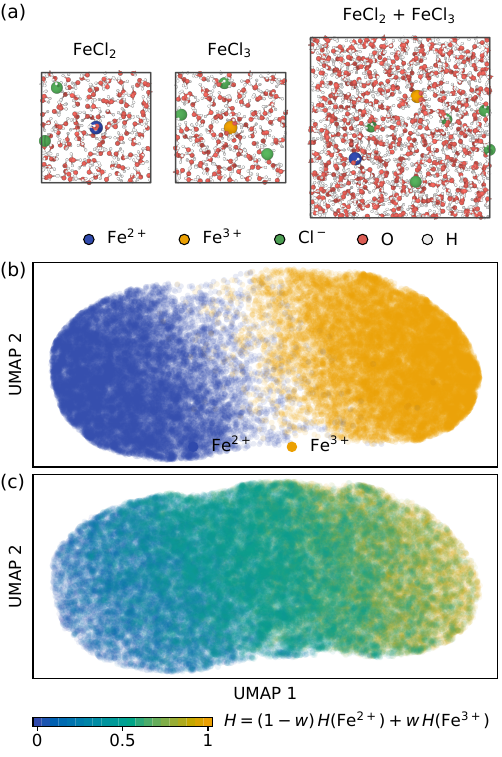}
    \caption{Solvated \FeII{} and \FeIII{} ions.
(a) Snapshots of the simulation cells: FeCl$_2$ and FeCl$_3$ in water, and a cell with one \FeII{}, one \FeIII{}, and five Cl$^-$ ions.
(b) UMAP embedding of the SOAP vectors of the iron environments (within \SI{3.0}{\angstrom}) from MD simulations of all three cells.
(c) Environments of the two iron ions in the cell with both oxidation states, simulated with $H_\xi = (1-\xi)\,H(\FeII,\FeIII) + \xi\,H(\FeIII,\FeII)$ for $\xi$ between 0 and 0.5.
The color shows the weight $w$ of the \FeIII{} state for each ion: $w = \xi$ for the ion that is \FeII{} at $\xi = 0$, and $w = 1-\xi$ for the other ion.}
    \label{fig:iron_soap}
\end{figure}

Generating reliable DFT reference data is a challenge in itself for this system.
Semilocal functionals suffer from the delocalization error, which spreads electrons over too many atoms and leads to spurious fractional charges~\cite{ruzsinszkySpuriousFractionalCharge2006,cohenInsightsCurrentLimitations2008}, and open-shell transition-metal ions are particularly affected~\cite{cramerDensityFunctionalTheory2009}.
As described in Sec.~\ref{ssec:dft_data}, PBE~\cite{perdewGeneralizedGradientApproximation1996} localized the charges on the Fe ions worst in our tests, r2SCAN~\cite{furnessAccurateNumericallyEfficient2020} slightly better, and LAK~\cite{lebedaBalancingContributionsGradient2024} best.
Hybrid functionals reduce the delocalization error~\cite{vydrovTestsFunctionalsSystems2007} and have been applied to this redox pair~\cite{mandalHybridFunctionalPlane2023}, but they are too expensive for a database of this size.
Even with LAK, part of the spin moved from one ion to the other in cells with two Fe ions.
Fixing only the total magnetic moment, with either parallel or antiparallel initial moments, did not prevent this.
Only a constraint on the magnetic moment of each Fe complex~\cite{kadukConstrainedDensityFunctional2012} gave consistent moments of \SI{4}{\bohrmagneton} for \FeII{} and \SI{5}{\bohrmagneton} for \FeIII{}.
In our partitioning, where a Cl$^-$ ion carries about \SI{-0.6}{\elementarycharge}, the charge of an Fe complex in a single-ion cell differs by about \SI{0.5}{\elementarycharge} between the two oxidation states at fixed geometry of the Fe complex.
In a mixed-valence cell, the magnetic moments swap completely, but the charge of each complex differs by only about \SI{0.35}{\elementarycharge} between the two assignments of the oxidation states.
This may be due to the delocalization error that remains with LAK, because the spin constraint fixes the magnetic moment of each complex but not its charge.
As a practical compromise, we generated the Fe--Cl--H$_2$O database with LAK and a constraint on the magnetic moment of each Fe complex, which keeps each Fe ion in its assigned oxidation state while accepting the reduced charge contrast in mixed-valence cells. Constructing a reference database with hybrid functionals to further suppress the delocalization error is beyond the scope of the present work and left for future work.

\begin{figure*}
    \centering
    \includegraphics[width=1.0\linewidth]{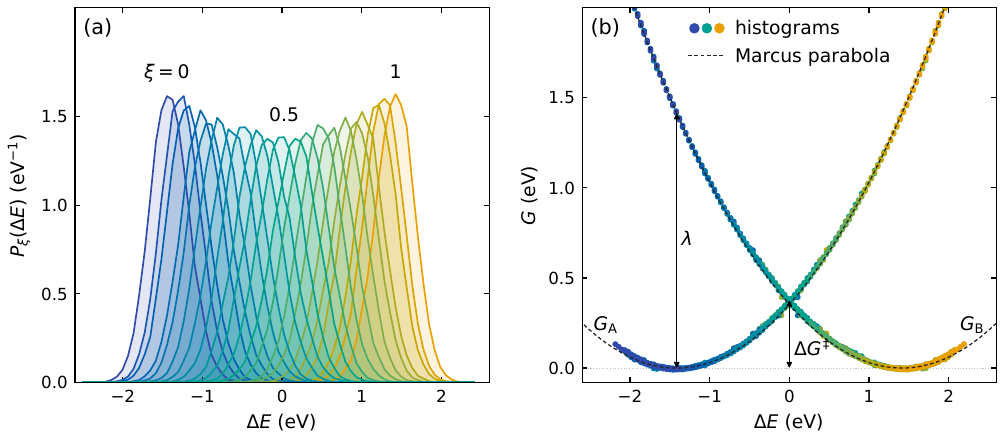}
    \caption{Free energy of electron transfer between \FeII{} and \FeIII{} in water.
(a) Probability distributions of the vertical energy gap
$\Delta E = H(\FeII,\FeIII) - H(\FeIII,\FeII)$ between the two
oxidation-state assignments at fixed geometry. Each curve is one window
(three pooled \SI{100}{\pico\second} runs) of the cell with two iron ions and five Cl$^-$ ions,
run with $H_\xi = (1-\xi)\,H(\FeII,\FeIII) + \xi\,H(\FeIII,\FeII)$;
curves with $\xi > 0.5$ are the mirror images of those with $\xi < 0.5$.
(b) Free energy curves of both states as a function of $\Delta E$. Each point
is one histogram bin of one window, colored as in (a) and shifted by the
free energy of that window from thermodynamic integration over $\xi$.
$\lambda = \SI{1.41}{\electronvolt}$ is the reorganization energy and
$\Delta G^\ddagger = \SI{0.38}{\electronvolt}$ the barrier. Dashed: Marcus parabolas
$(\Delta E \pm \lambda)^2/4\lambda$, obtained from the $\xi = 0$ simulation
alone. They agree closely with the full result but give a slightly lower barrier,
$\lambda/4 = \SI{0.35}{\electronvolt}$.
}
    \label{fig:marcus_parabola}
\end{figure*}

Figure~\ref{fig:iron_soap}(a) shows the three cells we simulated by MD: FeCl$_2$ in water, FeCl$_3$ in water, and a mixed-valence cell with one \FeII{}, one \FeIII{}, and five Cl$^-$ ions.
In all three cells, the Cl$^-$ counterions maintain overall charge neutrality and avoid the need for a homogeneous background charge.
To analyze the local environments of the iron ions, we computed SOAP vectors~\cite{bartokRepresentingChemicalEnvironments2013} and reduced their dimensionality with uniform manifold approximation and projection (UMAP)~\cite{mcinnesUMAPUniformManifold2018}.
The resulting embedding in Fig.~\ref{fig:iron_soap}(b) contains environments from the simulations with a single iron ion as well as from the simulation with two iron ions.
The presence of the second ion changes the environments only slightly.
The \FeII{} and \FeIII{} environments clearly differ and hardly overlap, indicating that electron transfer requires a substantial reorganization of the solvation shells.

To sample the transition region and to test whether the free energy curves follow the parabolic form assumed in Marcus theory, we performed thermodynamic integration in the mixed-valence cell at $R = \SI{5.5}{\angstrom}$.
For this, we coupled the two diabatic Hamiltonians, state~A with ion~1 as \FeII{} and ion~2 as \FeIII{} and state~B with the swapped oxidation states, via $H_\xi = (1-\xi)\,H_\mathrm{A} + \xi\,H_\mathrm{B}$.
We sampled $\xi = 0, 0.05, \dots, 0.5$ with three \SI{100}{\pico\second} runs each; by symmetry of the two equivalent iron ions, windows with $\xi > 0.5$ follow from $1-\xi$ by exchanging the two ions.
As shown in Fig.~\ref{fig:iron_soap}(c), this coupling smoothly samples the transition region between the \FeII{} and \FeIII{} solvation environments.
Using the vertical energy gap $\Delta E = H_\mathrm{A} - H_\mathrm{B}$ at fixed geometry as the reaction coordinate, we obtained the probability distributions shown in Fig.~\ref{fig:marcus_parabola}(a).
From these distributions, we reconstructed the diabatic free energy curves $G_\mathrm{A}(\Delta E)$ and $G_\mathrm{B}(\Delta E)$ by thermodynamic integration and histogram reweighting, as detailed in Sec.~S2 of the Supplementary Information.
At $\xi = 0$, the distribution of $\Delta E$ is centered at about \SI{-1.4}{\electronvolt}, whereas at $\xi = 0.5$ it is centered around zero.
Under the linear-response assumption of Marcus theory, the distribution of $\Delta E$ is Gaussian, the free energy curves reduce to the parabolas $G_{\mathrm{A,B}}(\Delta E) = (\Delta E \pm \lambda)^2 / (4\lambda)$, and the reorganization energy follows directly from the average energy gap in state~A, $\lambda = -\langle \Delta E \rangle_{\xi=0} = \SI{1.41}{\electronvolt}$.
Because the sampled distributions are indeed nearly Gaussian, the full free energy curves in Fig.~\ref{fig:marcus_parabola}(b) agree closely with these Marcus parabolas obtained from the $\xi = 0$ simulation alone, yielding a barrier of $\Delta G^\ddagger = \SI{0.38}{\electronvolt}$.

\begin{figure}
    \centering
    \includegraphics[width=1.0\linewidth]{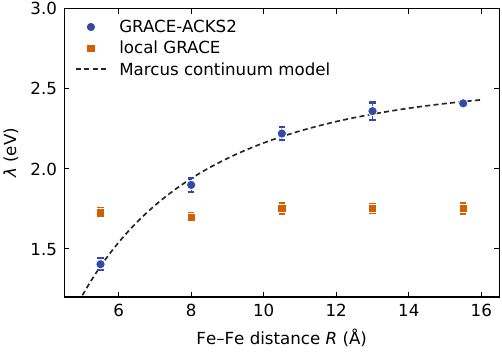}
    \caption{Reorganization energy $\lambda$ of the \FeII{}/\FeIII{} self-exchange as a function of the Fe--Fe distance $R$ in a cubic cell of side length \SI{25.87}{\angstrom} with 679 water molecules and five Cl$^-$ counterions.
    Blue circles show GRACE-ACKS2 and orange squares show a purely local GRACE model.
    The dashed line shows the periodic Marcus continuum curve with $\varepsilon_\mathrm{s} = 78$, where $\varepsilon_\infty$ and the distance-independent contribution from $\lambda_{\mathrm{in}}$ and the effective cavity radius $a$ are fitted to the GRACE-ACKS2 data, giving $\varepsilon_\infty = 1.38$.}
    \label{fig:fe_lambda_R}
\end{figure}

According to Marcus theory~\cite{marcusTheoryOxidationReductionReactions1956}, the reorganization energy, $\lambda$, depends on the distance $R$ between the two iron ions.
Because the parabolic assumption holds closely, we can determine $\lambda(R)$ directly from equilibrium simulations of the end states at $\xi = 0$ and $\xi = 1$, without performing a full thermodynamic integration at each separation.
Figure~\ref{fig:fe_lambda_R} shows $\lambda(R)$ in a cubic cell of side length \SI{25.87}{\angstrom} with two iron ions, five Cl$^-$ counterions, and 679 water molecules, where the two Fe ions are held at fixed separations from \SI{5.5}{\angstrom} to \SI{15.5}{\angstrom} along the body diagonal.
For GRACE-ACKS2, $\lambda$ increases from \SI{1.40}{\electronvolt} at \SI{5.5}{\angstrom} to \SI{2.41}{\electronvolt} at \SI{15.5}{\angstrom}, whereas a purely local GRACE model remains nearly flat at about \SI{1.74}{\electronvolt}.
This difference arises although both models give nearly identical hydration shells of Fe$^{2+}$ and Fe$^{3+}$, as shown in Fig.~S6.
In the dielectric continuum model of Marcus~\cite{marcusTheoryOxidationReductionReactions1956,marcusElectronTransfersChemistry1985}, the reorganization energy comprises an inner-sphere term $\lambda_{\mathrm{in}}$ from the first solvation shells and an outer-sphere term from the surrounding solvent,
\begin{equation}
    \lambda(R) = \lambda_{\mathrm{in}} + \left(\frac{1}{\varepsilon_\infty} - \frac{1}{\varepsilon_\mathrm{s}}\right) \frac{e^2}{4\pi\varepsilon_0} \left(\frac{1}{a} - \frac{1}{R}\right),
\end{equation}
where $a$ is the effective cavity radius of the solvated complexes and $\varepsilon_\infty$ and $\varepsilon_\mathrm{s}$ are the optical and static dielectric constants of water.
To compare with the periodic simulation cell, we replace $1/R$ by the corresponding Ewald potential~\cite{ayalaClassicalPointCharge2008}, as detailed in Sec.~S2 of the Supplementary Information, and set $\varepsilon_\mathrm{s}$ to the experimental value of 78.
Since $\lambda_{\mathrm{in}}$ and $a$ only contribute a constant vertical shift, we fit this offset together with $\varepsilon_\infty$ to the GRACE-ACKS2 data.
The fit gives $\varepsilon_\infty = 1.38$, which is lower than the experimental value of 1.78, so $\lambda$ increases somewhat more steeply with $R$ than the continuum model with the experimental constants predicts.
After accounting for the periodic self-image term, the offset is consistent, for example, with $\lambda_{\mathrm{in}} = \SI{0.6}{\electronvolt}$, as calculated by Rosso and Rustad for hexaaqua iron clusters~\cite{rossoInitioCalculationHomogeneous2000}, and $a \approx \SI{3.8}{\angstrom}$, which lies at the inner edge of the second hydration shell in Fig.~S6.
The resulting dashed curve in Fig.~\ref{fig:fe_lambda_R} agrees closely with the simulation points over the full range.
GRACE-ACKS2 therefore captures both the long-range $1/R$ electrostatic interaction between the redox centers and the electronic polarizability of water, which a purely local model cannot describe.
A model with charges predicted from the local environment~\cite{artrithHighdimensionalNeuralnetworkPotentials2011} would include the $1/R$ interaction, but at fixed geometry its charges do not respond to an electric field, so that it has $\varepsilon_\infty = 1$. In the continuum model, this increases the outer-sphere reorganization energy by a factor of about 1.8 compared with the experimental $\varepsilon_\infty$.
In contrast, GRACE-QEq screens the field in the water film of Fig.~\ref{fig:screening} completely, so that $\varepsilon_\infty$ and therefore also $\varepsilon_\mathrm{s}$ are infinite for a QEq-type model. In the continuum model, the outer-sphere term then vanishes, so that $\lambda$ would not depend on $R$, as for the purely local model.

Comparing the reorganization energy quantitatively with the literature is not straightforward, because published estimates refer to different quantities, such as single-ion oxidation~\cite{seidelValencePhotoemissionSpectra2011,mandalHybridFunctionalPlane2023} rather than two-ion self-exchange, as well as different Fe--Fe distances, cell sizes, and continuum model assumptions.
The most direct comparison is around $R = \SI{5.5}{\angstrom}$, the separation commonly adopted in self-exchange studies~\cite{kuharskiMolecularModelAqueous1988}, where the thermodynamic integration with GRACE-ACKS2 yields $\lambda = \SI{1.41}{\electronvolt}$.
By combining experimental exchange rates with ab initio gas-phase calculations of the iron complexes, the dielectric continuum model, and further modeling assumptions for the rate prefactor, Rosso and Rustad arrived at $\lambda = \SI{2.1}{\electronvolt}$ at \SI{5.32}{\angstrom}~\cite{rossoInitioCalculationHomogeneous2000}.
Using a classical non-polarizable force field at \SI{5.5}{\angstrom} in a cell of 265 water molecules, Lawrence and Manolopoulos obtained a substantially larger value of $\lambda = \SI{3.0}{\electronvolt}$ and attributed this overestimation largely to the missing electronic polarizability of water in their model~\cite{lawrenceConfirmingRoleNuclear2020,kingInvestigationFreeEnergy1990}.
The most directly comparable study is that of Sit et al., who performed ab initio MD simulations at \SI{5.5}{\angstrom} with constrained $d$-orbital occupations in a cell of 62 water molecules and obtained $\lambda = \SI{2.0}{\electronvolt}$~\cite{sitRealisticQuantitativeDescriptions2006}.
The difference of about \SI{0.6}{\electronvolt} relative to this value can arise from the explicit Cl$^-$ counterions instead of a homogeneous background charge and from differences in the exchange-correlation functional and constraint scheme.
The position of the counterions also affects $\lambda$. In simulations with an earlier fit to the same data, a Cl$^-$ ion between the two Fe ions at $R = \SI{8}{\angstrom}$ lowered $\lambda$ by about \SI{0.2}{\electronvolt}.
In addition, although LAK distinguishes the \FeII{} and \FeIII{} states more clearly than PBE and r2SCAN, it overestimates the density of water, so that our simulations were run at \SI{1.2}{\gram\per\cubic\centi\meter}, well above the experimental density.

\section{Conclusion and outlook}

In this work, we developed a machine learning interatomic potential for simulating
electrochemical systems. The proposed approach combines an equivariant machine learning model with the ACKS2 charge-equilibration scheme. In the present implementation, we use GRACE as the local model. We
trained two models, one for the Cu--H$_2$O system with a focus on copper--water interfaces and one for the Fe--Cl--H$_2$O system to study solvated FeCl$_2$ and FeCl$_3$ in water.
The training data comprise electronic ground-state DFT calculations and DFT calculations
with fixed atom-centered external potentials. The latter sample electronically perturbed
states and teach the model how the system responds to electric perturbations.

The Cu--H$_2$O model describes both the complete screening of a metal and the partial
screening of an insulator, as in DFT. It thereby avoids the known shortcoming of QEq-type
charge equilibration, which predicts metallic behavior for every
material~\cite{leewarrenOriginControlSuperlinear2008,mathieuSplitChargeEquilibration2007}. Response properties such as
Born effective charges can also be computed directly from the model.

We demonstrated two applications. In the first, we simulated electrified copper--water
interfaces. A water film is placed between two copper electrodes that exchange charge
through an external circuit, so that a potential difference can be applied across the
cell. The model reproduces the expected electric response of both the metal and the
dielectric under dynamical conditions as well. Moreover, the interfacial water
rearranges in response to the field: depending on the sign of the electrode charge,
either oxygen or hydrogen atoms accumulate in the contact layer. Adding ions to the
electrolyte would screen the field in the bulk solution and give direct access to the
double-layer capacitance of the interface. In the second, the model represents the diabatic
\FeII{} and \FeIII{} states. We used it to compute the reorganization energy of the
\FeII/\FeIII{} self-exchange, the central quantity in Marcus theory for predicting
electron-transfer rates.
In contrast to a purely local model, GRACE-ACKS2 reproduces the increase of $\lambda$ with the Fe--Fe distance expected from the Marcus continuum model. We further explain why fixed-charge and QEq-type models are generally incapable of capturing this effect.

Nevertheless, several challenges remain. Although the model provides a qualitatively
correct description of the underlying physics, quantitative discrepancies with DFT persist. We attribute
these mainly to the purely monopolar charge representation, which neglects atomic
dipoles. In future work, we plan to include atomic dipoles in the model to improve the
quantitative agreement.

Two further challenges concern the training data. First, we use Gaussian Hirshfeld weight
functions both to define the atom-centered potentials in the perturbed calculations and to compute the
DFT charges used as training targets, which enter the training with a low weight. However, many
alternative partitioning schemes exist~\cite{manzIntroducingDDEC6Atomic2016,bultinckCriticalAnalysisExtension2007,momanyDeterminationPartialAtomic1978}, and the choice
among them is to some extent arbitrary. Training data that do not require a weight
function, such as slab geometries in an applied electric field, would remove this
dependence, but would also considerably restrict the flexibility in choosing the
training data.

Second, the reference data rely on semilocal DFT. While ACKS2 yields the correct
integer-charge dissociation limit~\cite{verstraelenACKS2AtomcondensedKohnSham2013}, GGA
and meta-GGA functionals suffer from delocalization error and predict spurious fractional
charges on separated fragments~\cite{ruzsinszkySpuriousFractionalCharge2006}.
Range-separated hybrids reduce the delocalization
error~\cite{vydrovTestsFunctionalsSystems2007} but are unsuitable for
metals~\cite{janeskoScreenedHybridDensity2009}, whereas self-interaction
corrections~\cite{perdewSelfinteractionCorrectionDensityfunctional1981,pedersonCommunicationSelfinteractionCorrection2014}
and coupled-cluster theory~\cite{masiosAvertingInfraredCatastrophe2023} remain impractical
for large extended-system databases. The most promising prospect is therefore offered by
emerging machine-learned exchange--correlation
functionals~\cite{luiseAccurateScalableExchangecorrelation2026b}.

Another challenge concerns reactions in which oxidation states change, such as the
hydrogen evolution reaction, where H changes from $+1$ in H$_2$O or H$_3$O$^+$ to $0$ in
H$_2$. For adiabatic reactions, energies and forces must remain continuous on a single
potential energy surface. This could be achieved via data augmentation by training
alternative oxidation-state assignments of the same structures to the same energies and
forces. For nonadiabatic processes such as \FeII/\FeIII{} electron transfer, discrete
switches between diabatic states are required instead. Since the model already provides
both diabatic surfaces, additionally predicting their electronic coupling would enable
surface-hopping simulations~\cite{tullyMolecularDynamicsElectronic1990,spencerFOBSHFragmentOrbitalbased2016}.

Finally, the bond softness is learned only indirectly from energies, forces, and charges and
is not fitted to DFT reference values. Expressions for computing it from DFT
exist, and it has been evaluated for molecular
systems~\cite{verstraelenACKS2AtomcondensedKohnSham2013,verstraelenDirectComputationParameters2014}. For metallic and partially metallic
systems, however, such a calculation is challenging, although it would enable a more
direct parametrization of ACKS2 models.

Overall, GRACE-ACKS2 establishes a unified framework for atomistic electrochemistry that treats metallic electrodes, dielectric electrolytes, and localized redox states on an equal footing. Combined with the extensions outlined above, it lays the foundation for predictive, large-scale simulations of complex electrified interfaces and electron-transfer reactions under realistic operating conditions.

\begin{acknowledgments}
The authors acknowledge helpful discussion with Anton Bochkarev, Martin Vondrák, Mike Finnis, Gábor Csányi, and William Baldwin.
The work leading to this publication was supported by the PRIME program of the German Academic
Exchange Service (DAAD) with funds from the German Federal Ministry of Research, Technology and Space
(BMFTR). The authors gratefully acknowledge the computing time made available to them on the high-performance computers Otus and Noctua 2 at the NHR Center Paderborn Center for Parallel Computing (PC2). This center is jointly supported by the Federal Ministry of Research, Technology and Space and the state governments participating in the National High-Performance Computing (NHR) joint funding program (www.nhr-verein.de/en/our-partners). Parts of the calculations for this publication were performed on the HPC cluster Elysium of the Ruhr University Bochum, subsidized by the DFG (INST 213/1055-1). The computational results have been achieved in part using the Austrian Scientific Computing (ASC) infrastructure. This research was funded in part by the Austrian Science Fund (FWF) [10.55776/COE5] (Cluster of Excellence MECS). For open access purposes, the author has applied a CC-BY public copyright license to any author accepted manuscript version arising from this submission.
\end{acknowledgments}

\section*{Conflicts of Interest}

Y.~L. and R.~D. hold equity interests in ACEworks GmbH, a company that provides services related to ACE and GRACE interatomic potentials. The authors declare no other competing interests.

\section*{AI Use Disclosure}

The authors used Claude (Anthropic; Opus 4.7, 4.8, 5, and 5.5), ChatGPT and Codex (OpenAI; GPT-5.5, GPT-5.6, and GPT-6), and Gemini 4 Neon (Google) for assistance with literature search, text editing and phrasing, and writing and debugging code. All prompts were directed by the authors, and all AI-assisted code and text were reviewed and verified by the authors. The authors take full responsibility for all scientific arguments, code, and final content.

\section*{Data Availability}

The code as well as the training data will be provided upon journal publication.

\appendix

\section{Voltage between electrodes in ACKS2}
\label{apx:voltage}

In QEq, a voltage between two electrodes can be applied simply by shifting the electronegativities of the electrode atoms. In ACKS2, an electrolyte between the electrodes is a dielectric that does not conduct charge from one electrode to the other, so this is not possible.
Instead, we transfer a scheme that was used with redoxSQE to simulate batteries~\cite{dappRedoxReactionsEmpirical2013} to ACKS2.
The two electrodes are connected by a wire, which transfers a charge $q_{\mathrm{ext}}$ directly from the left to the right electrode.
In the SQE picture, the energy of the system is then
\begin{equation}
  E_{\mathrm{redoxSQE}}
  = \frac{1}{2}\mathbf{Q}^T\mathbf{J}\mathbf{Q}
  + \frac{1}{2}\Delta\mathbf{Q}^T\mathbf{K}\Delta\mathbf{Q}
  + \boldsymbol{\chi}^T\Delta\mathbf{Q}
  + \frac{1}{2}\mathbf{p}^T\mathbf{W}\mathbf{p},
  \label{eq:redoxSQE}
\end{equation}
with
\begin{align}
  \mathbf{Q} &= \mathbf{Q}^{\mathrm{ref}}+\Delta\mathbf{Q}, \\
  \Delta\mathbf{Q} &= \mathbf{B}\mathbf{p}-\mathbf{s}_{\mathrm{inj}}\,q_{\mathrm{ext}}.
  \label{eq:dq_circuit}
\end{align}
Here, $\mathbf{J}$, $\mathbf{K}$, and $\boldsymbol{\chi}$ are the same as in Eq.~\eqref{eq:sqe}, $\mathbf{p}\in\mathbb{R}^{N_{\mathrm b}}$ contains the split charges of the $N_{\mathrm b}$ bonds, and $\mathbf{W}\in\mathbb{R}^{N_{\mathrm b}\times N_{\mathrm b}}$ is the diagonal matrix of the bond hardnesses $\kappa_{ij}$.
The incidence matrix $\mathbf{B}\in\mathbb{R}^{N\times N_{\mathrm b}}$ connects the split charges with the $N$ atoms. For a bond $e$ between atoms $i$ and $j$,
\begin{equation}
  B_{ke} =
  \begin{cases}
    +1, & k=i,\\
    -1, & k=j,\\
     0, & \text{otherwise},
  \end{cases}
  \label{eq:incidence}
\end{equation}
so that every column of $\mathbf{B}$ sums to zero.
The injection vector $\mathbf{s}_{\mathrm{inj}}$ specifies which atoms are connected to the wire,
\begin{equation}
  s_{\mathrm{inj},k} =
  \begin{cases}
    +1/N_L, & k \text{ in the left electrode},\\
    -1/N_R, & k \text{ in the right electrode},\\
     0, & \text{otherwise},
  \end{cases}
  \label{eq:s_inj}
\end{equation}
where $N_L$ and $N_R$ are the numbers of atoms in the two electrodes.
For given atomic charges, the first three terms of Eq.~\eqref{eq:redoxSQE} are fixed, and only the last term has to be minimized under the constraint of Eq.~\eqref{eq:dq_circuit},
\begin{equation}
  T(\Delta\mathbf{Q},q_{\mathrm{ext}})
  = \min_{\mathbf{p}:\,\mathbf{B}\mathbf{p}=\Delta\mathbf{Q}+\mathbf{s}_{\mathrm{inj}}q_{\mathrm{ext}}}
     \frac{1}{2}\mathbf{p}^T\mathbf{W}\mathbf{p} .
  \label{eq:circuitTransportPrimal}
\end{equation}
With the Lagrange multipliers $\mathbf{U}$, the corresponding Lagrangian is
\begin{equation}
  \mathcal{L}(\mathbf{p},\mathbf{U})
  = \frac{1}{2}\mathbf{p}^T\mathbf{W}\mathbf{p}
  - \mathbf{U}^T\left(\mathbf{B}\mathbf{p}-\Delta\mathbf{Q}-\mathbf{s}_{\mathrm{inj}}q_{\mathrm{ext}}\right).
  \label{eq:circuitTransportLagrangian}
\end{equation}
Its stationarity condition with respect to $\mathbf{p}$,
\begin{equation}
  \frac{\partial\mathcal{L}}{\partial\mathbf{p}}
  = \mathbf{W}\mathbf{p}-\mathbf{B}^T\mathbf{U} = \mathbf{0}
  \quad\Rightarrow\quad
  \mathbf{p} = \mathbf{W}^{-1}\mathbf{B}^T\mathbf{U},
\end{equation}
inserted into Eq.~\eqref{eq:circuitTransportLagrangian}, gives
\begin{equation}
  T = \max_{\mathbf{U}}\left[
      \Delta\mathbf{Q}^T\mathbf{U}
      + \frac{1}{2}\mathbf{U}^T\mathbf{X}\mathbf{U}
      + q_{\mathrm{ext}}\,\mathbf{s}_{\mathrm{inj}}^T\mathbf{U}\right],
\end{equation}
with $\mathbf{X} = -\mathbf{B}\mathbf{W}^{-1}\mathbf{B}^T$. The off-diagonal elements of $\mathbf{X}$ are the inverse bond hardnesses $1/\kappa_{ij}$, and its rows sum to zero, as in Eq.~\eqref{eq:x_matrix}.
Apart from the last term, $T$ therefore reproduces the potential-dependent terms of the ACKS2 energy, Eq.~\eqref{eq:acks2_energy}, and the energy of the system connected by the wire is
\begin{equation}
  E_{\mathrm{circuit}}
  = E_{\mathrm{ACKS2}}(\Delta\mathbf{Q},\mathbf{U})
  + q_{\mathrm{ext}}\,\mathbf{s}_{\mathrm{inj}}^T\mathbf{U},
\end{equation}
evaluated at its saddle point, as in Eq.~\eqref{eq:acks2_minmax}.
The voltage between the two electrodes is the energy required to transfer a further unit of charge through the wire. Since $E_{\mathrm{circuit}}$ is stationary with respect to $\Delta\mathbf{Q}$ and $\mathbf{U}$, only the explicit dependence on $q_{\mathrm{ext}}$ contributes,
\begin{equation}
  \Phi = \frac{\mathrm{d}E_{\mathrm{circuit}}}{\mathrm{d}q_{\mathrm{ext}}}
       = \mathbf{s}_{\mathrm{inj}}^T\mathbf{U} .
\end{equation}

\nopagebreak
\section{Born effective charges}
\label{apx:born_effective}

The Born effective charges describe both the force on an atom in a homogeneous electric
field and the change of the polarization when the atom is displaced,
\begin{equation}
  Z^{*}_{k,\alpha\beta}
  = \Omega\,\frac{\partial P_\alpha}{\partial R_{k\beta}}
  = \frac{\partial m_\alpha}{\partial R_{k\beta}},
  \label{eq:born_charges}
\end{equation}
where $\Omega$ is the cell volume, $\mathbf P$ is the polarization, and $\mathbf m=\Omega\mathbf P$
is the corresponding cell dipole.
In the ACKS2 model, the polarization arises only from the atomic charges, which consist of
the reference charges and the split charges,
\begin{equation}
  Q_i = Q_i^{\mathrm{ref}} + \sum_j p_{ij},
  \qquad
  p_{ij} = X_{ij}\,(U_i-U_j) = -p_{ji},
\end{equation}
where $p_{ij}$ is the charge transferred from atom $j$ to atom $i$, $X_{ij}$ is the bond softness,
and the sum runs over all neighbors within the cutoff, including periodic images.

For a finite system, the dipole $\sum_i Q_i\mathbf R_i$ can be rewritten with $p_{ji}=-p_{ij}$ as
a sum over bonds,
\begin{equation}
  \mathbf m = \sum_i Q_i^{\mathrm{ref}}\mathbf R_i - \frac12\sum_i\sum_j p_{ij}\mathbf D_{ij},
  \label{eq:bond_dipole}
\end{equation}
in which every split charge contributes the dipole $-p_{ij}\mathbf D_{ij}$ along its bond vector
$\mathbf D_{ij}=\mathbf R_j-\mathbf R_i$, and the factor $\frac12$ corrects for counting each bond
twice. In a periodic cell, only this bond form is well defined. The dipole
$\sum_i Q_i\mathbf R_i$ depends on which periodic image of each atom is used: moving atom $i$
by a lattice vector changes it by $Q_i$ times this vector, which is a polarization quantum
only for integer charges. In Eq.~\eqref{eq:bond_dipole}, the non-integer split charges enter
only through the bond vectors
\begin{equation}
  \mathbf D_{ij} = \mathbf R_j + \mathbf L\mathbf n_{ij} - \mathbf R_i ,
\end{equation}
which connect atom $i$ with the periodic image of atom $j$ it interacts with; the columns of
$\mathbf L$ are the lattice vectors, and $\mathbf n_{ij}$ is an integer vector. These bond
vectors do not depend on the choice of images, and the integer reference charges change
$\mathbf m$ only by polarization quanta. Equation~\eqref{eq:bond_dipole} therefore defines the
dipole on a single polarization branch, and its derivative, Eq.~\eqref{eq:born_charges}, is
unique. We evaluate it by automatic differentiation, which includes the response of the
split charges to the displacement.

\bibliography{references}

\end{document}


\beginsupplement
\begin{center}
  {\LARGE Supplementary Information for:\\[0.3em] Machine learning interatomic potentials for electrochemistry: Merging GRACE with ACKS2 charge equilibration}\\[1em]
  {\large Linus C. Erhard, Johannes Schörghuber, Liangzhao Huang, Yury
Lysogorskiy, Aleix Comas-Vives, Ralf Drautz, and Georg K. H. Madsen}
\end{center}

\section{Sampling of the \texorpdfstring{Fe--Cl--H$_2$O}{Fe-Cl-H2O} database}
\label{ssec:fe_sampling}

The composition of the database is given in Table~\ref{tab:dataset}. All MD simulations for sampling the structures were performed with LAMMPS~\cite{thompsonLAMMPSFlexibleSimulation2022} or ASE~\cite{larsenAtomicSimulationEnvironment2017} in
the NVT ensemble, using a Nos\'e--Hoover chain thermostat
and a time step of \SI{0.5}{\femto\second}. The structures of batch~1 were taken from \SI{125}{\pico\second}
simulations at \SI{350}{\kelvin} with the GRACE-2L-SMAX-medium foundation
model~\cite{lysogorskiyGraphAtomicCluster2026,bochkarevExploringExtremesAtomic2026}, for \SI{15}{\angstrom} boxes containing 128 water molecules and one
FeCl$_2$ or FeCl$_3$ unit, saving one snapshot every \SI{2.5}{\pico\second}. We then fine-tuned
GRACE-2L-SMAX-OMAT-medium separately on the FeCl$_2$ and FeCl$_3$ data of
batch~1 and repeated the simulations with each of the two models (batch~2).
Next, we fine-tuned GRACE-2L-SMAX-OMAT-medium on batches 1 and 2 together and
used this model to run simulations at \SI{500}{\kelvin} for the FeCl$_2$ and FeCl$_3$ boxes
and for a \SI{17}{\angstrom} box containing 160 water molecules, two Fe, and five Cl ions
(Fe$_2$Cl$_5$; batch~3). This box was built by inserting the ions into a
pre-equilibrated water box and then equilibrated for \SI{125}{\pico\second} at \SI{350}{\kelvin} with a
model fine-tuned on batch~1.

We then sampled in three rounds (batches 4--6) with GRACE-ACKS2 models, each
trained on all data available at that point. Each round consisted of 20
simulations per system at \SI{300}{\kelvin}, each up to \SI{25}{\pico\second} long and started from the same
20 structures in every round. A simulation was stopped when an energy, force, or
charge became non-finite or a force exceeded \SI{10}{\electronvolt\per\angstrom}, so the last snapshot often
precedes a failure of the model.
From each simulation, we added the last snapshot to the database and, in batches 4 and 6,
also the snapshot halfway through the trajectory. In batch~4, we skipped final snapshots with
H--H contacts shorter than \SI{0.95}{\angstrom} and used the latest snapshot without such contacts
instead.
Batches 4 and 5 covered all three systems, batch~6 only the Fe$_2$Cl$_5$ boxes.

For batch 7, we rescaled structures of batches 1--6 to densities from 0.8 to \SI{1.5}{\gram\per\cubic\centi\meter}.
Each water molecule was moved as a rigid unit, and each Fe ion together with its six nearest water molecules,
so that the Fe--O bonds were not compressed.
After a short FIRE relaxation, we ran \SI{30}{\pico\second} NVT simulations at \SI{500}{\kelvin}.
Frames after the first unphysical event, such as a dissociated water molecule or an Fe--O distance below
\SI{1.75}{\angstrom}, were not used.

For the modified single-ion boxes, we used FeCl$_2$ and FeCl$_3$ boxes with a converged ground state and
no Cl ion in the first coordination shell of the Fe ion.
The removed or added Cl ion is at least \SI{6}{\angstrom} away from the Fe ion.

\section{Thermodynamic integration and periodic Marcus continuum model}
\label{ssec:ti_marcus}

To characterize the electron transfer between \FeII{} and \FeIII{}, we consider the two diabatic states, state~A with Hamiltonian $H_\mathrm{A} = H(\FeII,\FeIII)$ and the swapped state~B with Hamiltonian $H_\mathrm{B} = H(\FeIII,\FeII)$.
As the reaction coordinate, we use the vertical energy gap between the two states at fixed nuclear geometry,
\begin{equation}
    \Delta E = H_\mathrm{A} - H_\mathrm{B}.
\end{equation}
The free energy curve of state~A along $\Delta E$ is defined up to a constant by the probability distribution $P_\mathrm{A}(\Delta E)$ sampled in equilibrium MD of state~A,
\begin{equation}
    G_\mathrm{A}(\Delta E) = -k_\mathrm{B}T \ln P_\mathrm{A}(\Delta E).
\end{equation}
In practice, however, an unbiased simulation of state~A stays close to its own minimum near $\Delta E = -\lambda$ and virtually never visits the crossing region around $\Delta E = 0$, where $H_\mathrm{A} = H_\mathrm{B}$ and electron transfer can occur.

To force the system to sample intermediate solvation environments, we run simulations on a linearly mixed Hamiltonian,
\begin{equation}
    H_\xi = (1-\xi)\,H_\mathrm{A} + \xi\,H_\mathrm{B} = H_\mathrm{A} - \xi\,\Delta E,
\end{equation}
for coupling values $\xi$ between $0$ and $1$.
At $\xi = 0$ and $\xi = 1$ this recovers the pure states~A and~B, whereas intermediate values bias the solvent toward the transition region.
Because every nuclear configuration in window $\xi$ carries a Boltzmann weight proportional to $e^{-H_\xi / k_\mathrm{B}T} = e^{-H_\mathrm{A} / k_\mathrm{B}T}\,e^{\xi\,\Delta E / k_\mathrm{B}T}$, the sampled histogram $P_\xi(\Delta E)$, plotted for each window in Fig.~9(a) of the main text, differs from the unbiased distribution $P_\mathrm{A}(\Delta E)$ only by this known exponential factor and the ratio of partition functions $Z_\mathrm{A}/Z_\xi = e^{G(\xi)/k_\mathrm{B}T}$,
\begin{equation}
    P_\xi(\Delta E) = P_\mathrm{A}(\Delta E)\, e^{\xi\,\Delta E / k_\mathrm{B}T}\, e^{G(\xi)/k_\mathrm{B}T},
\end{equation}
where $G(\xi) = -k_\mathrm{B}T \ln(Z_\xi / Z_\mathrm{A})$ is the free energy of $H_\xi$ relative to state~A.
Differentiating $G(\xi)$ with respect to $\xi$ gives $\mathrm{d}G/\mathrm{d}\xi = \langle \partial H_\xi / \partial \xi \rangle_\xi = -\langle \Delta E \rangle_\xi$, so the offset $G(\xi)$ is obtained directly by integrating the average energy gap over $\xi$,
\begin{equation}
    G(\xi) = -\int_0^{\xi} \langle \Delta E \rangle_{\xi'} \, \mathrm{d}\xi'.
\end{equation}
Taking the logarithm of $P_\xi(\Delta E)$ and removing the bias factor therefore maps every window onto a segment of the unbiased free energy curve of state~A,
\begin{equation}
    G_\mathrm{A}(\Delta E) = -k_\mathrm{B}T \ln P_\xi(\Delta E) + \xi\,\Delta E + G(\xi).
\end{equation}
Furthermore, setting $\xi = 1$ with $G(1) = 0$, which holds because states~A and~B are symmetric by exchanging the two iron ions, yields $P_\mathrm{B}(\Delta E) = P_\mathrm{A}(\Delta E)\,e^{\Delta E / k_\mathrm{B}T}$ and thus the exact relation
\begin{equation}
    G_\mathrm{B}(\Delta E) = G_\mathrm{A}(\Delta E) - \Delta E .
    \label{eq:GB_GA}
\end{equation}
The reconstructed free energy curves $G_\mathrm{A}(\Delta E)$ and $G_\mathrm{B}(\Delta E)$ from all windows are shown as colored symbols in Fig.~9(b) of the main text.
By the same symmetry, windows with $\xi > 0.5$ follow from $1-\xi$ by exchanging the two iron ions.

Finally, if $P_\mathrm{A}(\Delta E)$ is Gaussian with mean $-\lambda$ and variance $\sigma^2$, then $G_\mathrm{A}(\Delta E) = -k_\mathrm{B}T \ln P_\mathrm{A}(\Delta E)$ is a parabola, $G_\mathrm{A}(\Delta E) = k_\mathrm{B}T\,(\Delta E + \lambda)^2 / (2\sigma^2)$, and by symmetry $G_\mathrm{B}(\Delta E) = G_\mathrm{A}(-\Delta E) = k_\mathrm{B}T\,(\Delta E - \lambda)^2 / (2\sigma^2)$.
Subtracting the two gives $G_\mathrm{A}(\Delta E) - G_\mathrm{B}(\Delta E) = 2\lambda k_\mathrm{B}T\,\Delta E / \sigma^2$.
For this to satisfy Eq.~\eqref{eq:GB_GA}, the variance must obey $\sigma^2 = 2\lambda k_\mathrm{B}T$, which uniquely fixes both idealized Marcus parabolas, shown as dashed curves in Fig.~9(b), to
\begin{equation}
    G_\mathrm{A,B}(\Delta E) = \frac{(\Delta E \pm \lambda)^2}{4\lambda}.
\end{equation}

For the distance-dependent reorganization energy shown in Fig.~10 of the main text, we determined $\lambda(R)$ in a cubic periodic simulation cell of side length $L$ at each fixed Fe--Fe separation $R$ by averaging the energy cost of swapping the oxidation states over independent equilibrium simulations of both equivalent end states, state~A at $\xi = 0$ and state~B at $\xi = 1$.
Each simulation gives one estimate of $\lambda$, and the error bars in Fig.~10 show the standard deviation of these estimates.
To compare with Marcus continuum theory in this periodic cell, the $1/R$ interaction is replaced by the periodic Ewald potential $\phi_{\mathrm{Ewald}}(\mathbf{R})$ of a unit point charge with a neutralizing background,
\begin{equation}
    \lambda(R) = c - \left(\frac{1}{\varepsilon_\infty} - \frac{1}{\varepsilon_\mathrm{s}}\right) \frac{e^2}{4\pi\varepsilon_0}\,\phi_{\mathrm{Ewald}}(\mathbf{R}),
\end{equation}
evaluated along the Fe--Fe vector $\mathbf{R}$ of length $R$ and plotted as the dashed curve in Fig.~10.
The constant $c$ is given by
\begin{equation}
    c = \lambda_{\mathrm{in}} + \left(\frac{1}{\varepsilon_\infty} - \frac{1}{\varepsilon_\mathrm{s}}\right) \frac{e^2}{4\pi\varepsilon_0} \left(\frac{1}{a} - \frac{2.8373}{L}\right),
\end{equation}
where $2.8373$ is the Wigner self-interaction constant of a simple cubic lattice.
Thus, $c$ collects the distance-independent inner-sphere reorganization energy $\lambda_{\mathrm{in}}$, the Born self-energy term proportional to $1/a$, and the periodic self-image contribution. It is fitted to the GRACE-ACKS2 data together with $\varepsilon_\infty$, while $\varepsilon_\mathrm{s}$ is fixed at 78.

\begin{figure}[htbp]
    \centering
    \includegraphics[width=0.7\linewidth]{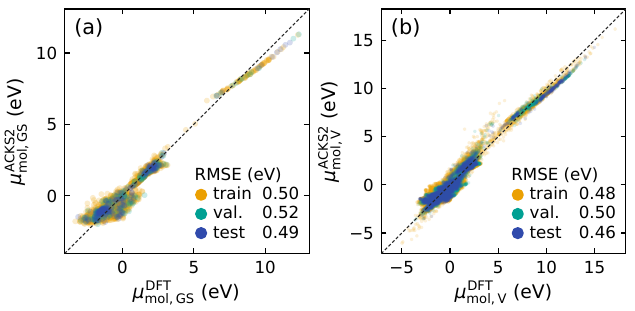}
    \caption{Scatter plots of the Fermi levels predicted by GRACE-ACKS2 against the corresponding DFT Fermi levels for the Cu--H$_2$O database. (a) shows the Fermi levels of the ground states, (b) those of the states with atomic perturbations.}
    \label{sfig:scatterplot_fermi_levels}
\end{figure}

\begin{figure}[htbp]
    \centering
    \includegraphics[width=1.0\linewidth]{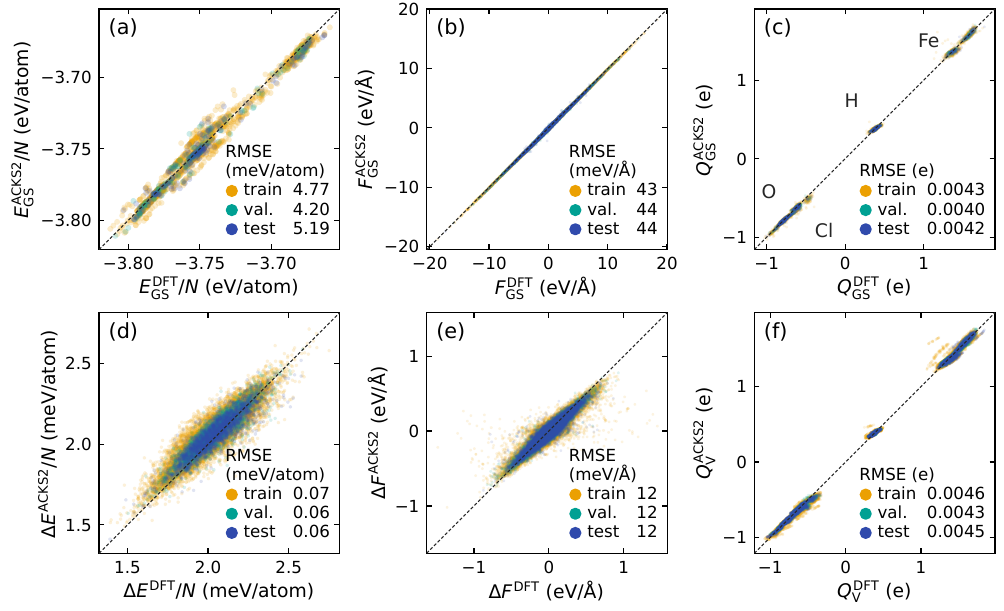}
    \caption{Scatter plots of energies, forces, and charges for the Fe--Cl--H$_2$O database. (a--c) compare the ground-state predictions of the GRACE-ACKS2 model with the DFT targets: energies per atom in (a), forces in (b), and atomic charges in (c). The DFT charges were partitioned with Gaussian Hirshfeld weight functions. (d--f) compare the perturbed calculations with DFT: the change in energy per atom from the ground state to the perturbed state, $\Delta E/N=(E_V-E_{\mathrm{GS}})/N$, in (d), the corresponding change in forces $\Delta\mathbf{F}$ in (e), and the charges of the perturbed calculations in (f). }
    \label{sfig:scatterplot_iron_all}
\end{figure}

\begin{figure}[htbp]
    \centering
    \includegraphics[width=1.0\linewidth]{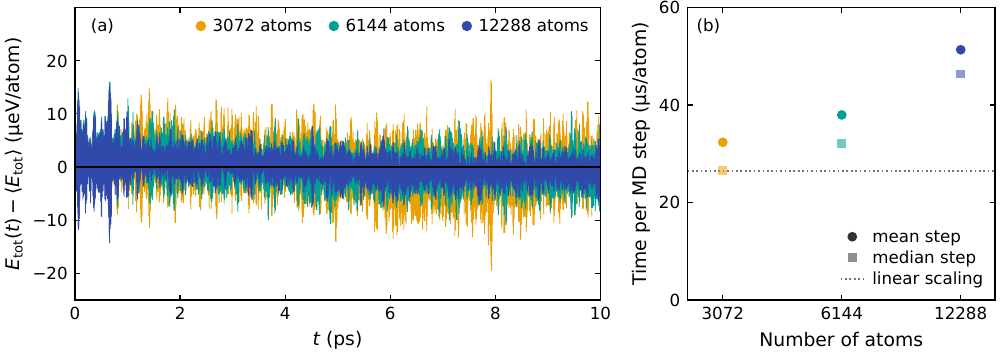}
    \caption{NVE molecular dynamics of the copper--water interface with GRACE-ACKS2 for the
3072-atom cell and its $2\times1$ and $2\times2$ lateral copies. The equations of motion were
integrated with the velocity Verlet algorithm, using a time step of \SI{0.5}{\femto\second} and a
total simulation time of \SI{10}{\pico\second}. (a) Total energy per atom relative to its mean
over the run; the total energy drifts by roughly \SI{-0.3}{\micro\electronvolt}/atom per
\si{\pico\second}. (b) Wall time per MD step and atom on one NVIDIA RTX 4070. The mean step is
averaged over all \num{20000} steps and includes the XLA compilation and the neighbor-list
rebuilds, which occur about every 16 steps. The median step is a typical step without XLA
compilation or neighbor-list rebuild. The dotted line marks linear scaling.}
    \label{sfig:nve_timing}
\end{figure}

\begin{figure}[htbp]
    \centering
    \includegraphics[width=0.5\linewidth]{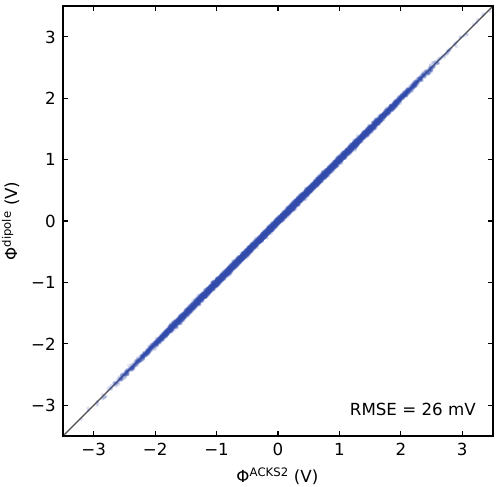}
    \caption{Voltage predicted by ACKS2 [Eq.~(15)] compared with the
voltage calculated with the dipole correction, for every frame of the 13
trajectories of the two-electrode copper--water MD.}
    \label{sfig:dipole_acks2_voltage}
\end{figure}

\begin{figure}[htbp]
    \centering
    \includegraphics[width=0.5\linewidth]{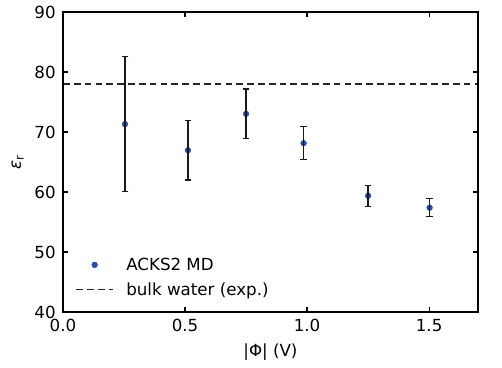}
    \caption{Dielectric constant of the water in the interior of the film in the two-electrode
copper--water MD, obtained from the electrode charge and the slope of the electrostatic
potential within \SI{10}{\angstrom} of the film midplane. Each point combines the runs at $+\Phi$
and $-\Phi$, the error bars are standard errors of the mean from block averaging, and the dashed
line marks the experimental value for bulk water.}
    \label{sfig:permittivity_voltage}
\end{figure}

\begin{figure}[htbp]
    \centering
    \includegraphics[width=0.7\linewidth]{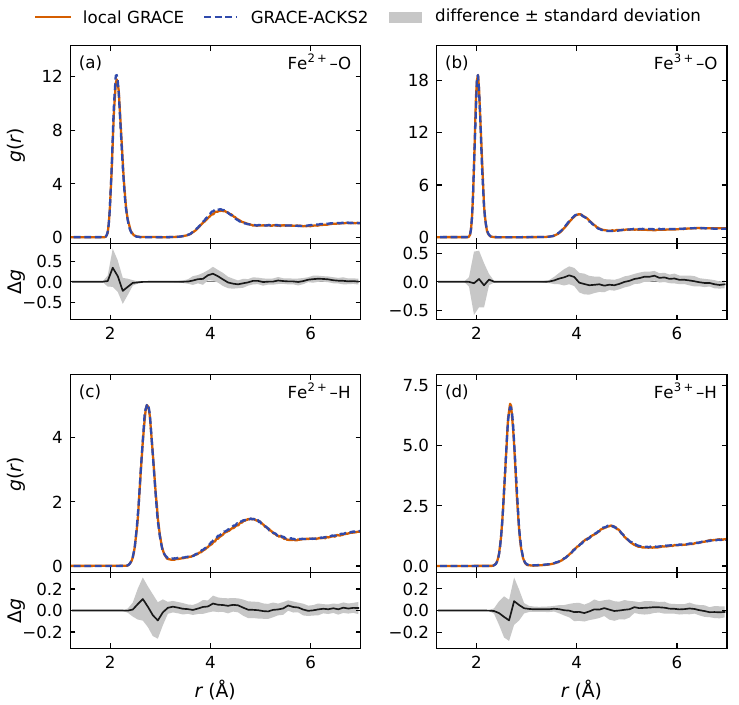}
    \caption{Radial distribution functions $g(r)$ of O and H around Fe$^{2+}$ and Fe$^{3+}$ in the $\lambda(R)$ simulations with GRACE-ACKS2 and local GRACE, averaged over all Fe--Fe distances. The lower panels show the difference $\Delta g$ between the two models, and the gray band marks its standard deviation over the 40 simulations.}
    \label{sfig:rdf_fe}
\end{figure}

\begin{table}[htbp]
    \centering
    \caption{Reference quantities and normalization factors for the
    data losses. The state index $s\in\{\mathrm{GS},V\}$ denotes the ground
    state or the state with fixed applied potentials.}
    \label{tab:loss_contributions}
    \begin{tabular}{cccc}
        \toprule
        Contribution $\alpha$ & Quantity $\mathbf y_{n,\alpha}$
        & $c_{n,\alpha}$ & $Z_\alpha$ \\
        \midrule
        $E_{\mathrm{GS}}$
        & $E_{n,\mathrm{GS}}$
        & $N_n^{-2}$ & $M$ \\
        $\Delta E$
        & $E_{n,V}-E_{n,\mathrm{GS}}$
        & $N_n^{-2}$ & $M$ \\
        $\mathbf F_{\mathrm{GS}}$
        & $(\mathbf F_{ni,\mathrm{GS}})_{i=1}^{N_n}$
        & $1$ & $3N_{\mathrm{atoms}}$ \\
        $\Delta\mathbf F$
        & $(\mathbf F_{ni,V}-\mathbf F_{ni,\mathrm{GS}})_{i=1}^{N_n}$
        & $1$ & $3N_{\mathrm{atoms}}$ \\
        $\mathbf Q_s$
        & $(Q_{ni,s})_{i=1}^{N_n}$
        & $N_n^{-1}$ & $M$ \\
        $\mu_{\mathrm{mol},s}$
        & $\mu_{\mathrm{mol},n,s}$
        & $1$ & $M$ \\
        \bottomrule
    \end{tabular}
\end{table}

\begin{table*}[t]
  \centering
  \small
  \setlength{\tabcolsep}{8pt}
  \caption{Composition of the Fe--Cl--H$_2$O database by sampling batch. Each entry
  gives the number of ground-state calculations / calculations with atomic
  external potentials (perturbed calculations). FeCl$_2$ and FeCl$_3$
  structures have one ground-state calculation each, Fe$_2$Cl$_5$ structures up
  to two, one per assignment of the oxidation states. The 414 Fe$_2$Cl$_5$
  ground-state calculations come from 272 structures. For each ground-state
  calculation, 15 perturbed calculations were started. Calculations that did not
  converge or in which a magnetic moment deviated by more than \SI{0.2}{\bohrmagneton}
  from its target are not counted.}
  \label{tab:dataset}
  \begin{tabular}{@{}clccccc@{}}
    \toprule
    Batch & Sampling model & $T$ (K) & FeCl$_2$ & FeCl$_3$ & Fe$_2$Cl$_5$ & H$_2$O \\
    \midrule
    1 & GRACE-2L-SMAX-medium
      & 350 & 50/750   & 50/750   & --       & -- \\
    2 & Fine-tuned\textsuperscript{a} on batch 1 (per system)
      & 350 & 49/735   & 49/735   & --       & -- \\
    3 & Fine-tuned\textsuperscript{a} on batches 1--2
      & 500 & 48/720   & 49/735   & 80/1159  & -- \\
    4 & GRACE-ACKS2 on batches 1--3
      & 300 & 38/561   & 40/600   & 57/840   & -- \\
    5 & GRACE-ACKS2 on batches 1--4
      & 300 & 19/270   & 20/300   & 29/411   & -- \\
    6 & GRACE-ACKS2 on batches 1--5
      & 300 & --       & --       & 59/878   & -- \\
    7 & GRACE-ACKS2\textsuperscript{b} on batches 1--6
      & 500 & 173/2507 & 140/2100 & 189/2747 & -- \\
    \midrule
    \multicolumn{3}{@{}l}{\FeII{} in \FeIII{} shell, Cl removed}
      & 58/746   & --       & --       & -- \\
    \multicolumn{3}{@{}l}{\FeII{} in \FeIII{} shell, water in place of Cl}
      & 27/213   & --       & --       & -- \\
    \multicolumn{3}{@{}l}{\FeIII{} in \FeII{} shell, Cl in place of water}
      & --       & 146/2150 & --       & -- \\
    \multicolumn{3}{@{}l}{Water, Ref.~\citenum{chengInitioThermodynamicsLiquid2019}}
      & --       & --       & --       & 462/6930 \\
    \midrule
    \multicolumn{3}{@{}l}{Total}
      & 462/6502 & 494/7370 & 414/6035 & 462/6930 \\
    \bottomrule
  \end{tabular}

  \medskip
  \raggedright\footnotesize
  \textsuperscript{a}\,Starting from GRACE-2L-SMAX-OMAT-medium.\\
  \textsuperscript{b}\,Eight models trained with different random seeds, at densities from 0.8 to \SI{1.5}{\gram\per\cubic\centi\meter}.
\end{table*}

\begin{table}[t]
  \centering
  \small
  \caption{Composition of the Cu--H$_2$O database. Each entry
  gives the number of ground-state calculations / calculations with atomic
  external potentials (perturbed calculations). $n_\mathrm{pert}$ is the
  number of distinct perturbations per ground-state calculation.}
  \label{tab:dataset_cu}
  \begin{tabular}{@{}lccc@{}}
    \toprule
    Structure       & Atoms    & Calculations  & $n_\mathrm{pert}$ \\
    \midrule
    Bulk water      & 192      & 1579/43\,905  & 28 \\
    Cu bulk         & 4--108   & 100/2730      & 28 \\
    Cu slabs        & 8--189   & 240/3358      & 14 \\
    Cu/water, flat  & 272--404 & 120/3318      & 28 \\
    Cu/water, rough & 483--613 & 238/2374      & 10 \\
    \midrule
    Total           &          & 2277/55\,685  &    \\
    \bottomrule
  \end{tabular}
\end{table}

\begin{table*}[htbp]
\caption{Hyperparameters of the Cu--H$_2$O and the Fe--Cl--H$_2$O model. Where only one
value is given, it applies to both models. For \FeII{}, a
second set of weights is added to the Fe weights of the linear layer of each readout, including
the atomic features of the bond softness; \FeIII{} uses the Fe weights alone.}
\label{stab:hyperparameters}
\begin{tabular}{@{}lcc@{}}
\toprule
 & Cu--H$_2$O & Fe--Cl--H$_2$O \\
\midrule
\multicolumn{3}{@{}l}{\textit{GRACE model}} \\
Layers & \multicolumn{2}{c}{1} \\
Cutoff radius & \multicolumn{2}{c}{\SI{6.0}{\angstrom}} \\
Maximum angular momentum $l_{\max}$ of the basis & \multicolumn{2}{c}{3} \\
Channels & \multicolumn{2}{c}{32} \\
Maximum body order & \multicolumn{2}{c}{4} \\
Element / oxidation-state embedding & \multicolumn{2}{c}{64 / 16} \\
Oxidation-state-specific readout weights & -- & \FeII{} \\
Oxidation states & Cu 0, H $+1$, O $-2$ & Fe $+2$/$+3$, Cl $-1$, H $+1$, O $-2$ \\
\midrule
\multicolumn{3}{@{}l}{\textit{Bond softness}} \\
Gaussians $N_G$ & \multicolumn{2}{c}{8} \\
Centers $r_k$ / width $w$ & \multicolumn{2}{c}{0--\SI{5.25}{\angstrom} / \SI{0.75}{\angstrom}} \\
Cutoff function $f_{\mathrm{env}}$ & \multicolumn{2}{c}{$1-153x^{16}+288x^{17}-136x^{18}$, $x=r/r_c$, $r_c=\SI{6}{\angstrom}$} \\
\midrule
\multicolumn{3}{@{}l}{\textit{Bond-softness regularization}} \\
Tolerated log deviation $\sigma_{\log}$ & \multicolumn{2}{c}{0.5} \\
Softness floor $s_{\mathrm{floor}}$ & \multicolumn{2}{c}{\SI{e-5}{\elementarycharge\per\volt}} \\
Minimum decay rate $\gamma_{\min}$ & \multicolumn{2}{c}{\SI{0.2}{\reciprocalangstrom}} \\
\midrule
\multicolumn{3}{@{}l}{\textit{Electrostatics}} \\
Gaussian widths $\sigma_i$ (\si{\angstrom}) & H 0.31, O 0.66, Cu 1.32 & H 0.31, O 0.66, Cl 1.02, Fe 1.32 \\
\midrule
Trainable parameters & 97\,656 & 133\,544 \\
\bottomrule
\end{tabular}
\end{table*}

\begin{table*}[htbp]
\caption{Training stages of the Cu--H$_2$O model. In each stage, some parameters are learned
while the others stay fixed. B denotes the shared GRACE backbone, SR the readout of the
short-range energy, and $\chi$, $\eta$, and $s$ the readouts of the electronegativity, the
atomic hardness, and the bond softness; $s$ also includes the remaining bond-softness
parameters. $s_{\mathrm{SR}}$ and $s_{\mathrm{ACKS2}}$ are the scaling factors of the
short-range and the ACKS2 energy contributions. Within each stage, the learning rate decays
along a cosine to $10^{-4}$. It is reset to $5\times10^{-3}$ at the start of stages~3 and 4
and to $3\times10^{-4}$ at the start of stage~5, while stage~2 continues at $10^{-4}$. The
loss is defined in Eq.~(20), and the table lists the weights of its terms:
the ground-state energy per atom $E_{\mathrm{GS}}/N$, force $\mathbf F_{\mathrm{GS}}$, charge
$Q_{\mathrm{GS}}$, and Fermi level $\mu_{\mathrm{mol,GS}}$, as well as the charge $Q_{V}$
and Fermi level $\mu_{\mathrm{mol},V}$ of the perturbed states and the changes in energy per atom
$\Delta E/N$ and in forces $\Delta\mathbf F$ from a ground state to its perturbed states. Each stage also uses the softness regularizers of Eq.~(22) with weights
$w_{\mathrm{MLP}}=10^{-3}$, $w_{\mathrm{curv}}=10^{-1}$, $w_{\mathrm{decay}}=10^{-3}$, and
$w_{\mathrm{env}}=10^{-1}$.
}
\label{stab:stages_cu}
\begin{tabular}{@{}cclcccrrrrrrrr@{}}
\toprule
 & & & & & & \multicolumn{8}{c}{Loss weights} \\
\cmidrule(l){7-14}
Stage & Epochs & Trained & $s_{\mathrm{SR}}$ & $s_{\mathrm{ACKS2}}$ & LR ($10^{-3}$)
  & $E_{\mathrm{GS}}/N$ & $\mathbf F_{\mathrm{GS}}$ & $Q_{\mathrm{GS}}$ & $Q_{V}$
  & $\mu_{\mathrm{mol,GS}}$ & $\mu_{\mathrm{mol},V}$ & $\Delta E/N$ & $\Delta\mathbf F$ \\
\midrule
1 & 1--400    & B, SR              & 1 & 0 & 5.0 $\to$ 0.1 &  1 & 20 & --  & --  & --  & --  & -- & -- \\
2 & 401--700  & B, SR              & 1 & 0 & 0.1           & 10 &  2 & --  & --  & --  & --  & -- & -- \\
3 & 701--1000 & $\chi$, $\eta$, $s$      & 1 & 1 & 5.0 $\to$ 0.1 & -- & -- & 2   & 2   & 0.5 & 0.5 & 10 & 20 \\
4 & 1001--1200 & SR                & 1 & 1 & 5.0 $\to$ 0.1 &  1 &  1 & --  & --  & --  & --  & -- & -- \\
5 & 1201--1500 & all               & 1 & 1 & 0.3 $\to$ 0.1 & 10 & 20 & 0.1 & 0.1 & 0.1 & 0.1 & 10 & 20 \\
\bottomrule
\end{tabular}
\end{table*}

\begin{table*}[htbp]
\caption{Training stages of the Fe--Cl--H$_2$O model, with the notation of
Table~\ref{stab:stages_cu}. The learning rate decays along a cosine to $10^{-4}$ by the
end of each stage, from the start values listed. Every stage also includes the four softness
regularizers of Eq.~(22), each with weight $w_r=10^{-5}$. }
\label{stab:stages_fe}
\begin{tabular}{@{}cclcccrrrrrr@{}}
\toprule
 & & & & & & \multicolumn{6}{c}{Loss weights} \\
\cmidrule(l){7-12}
Stage & Epochs & Trained & $s_{\mathrm{SR}}$ & $s_{\mathrm{ACKS2}}$ & LR ($10^{-3}$)
  & $E_{\mathrm{GS}}/N$ & $\mathbf F_{\mathrm{GS}}$ & $Q_{\mathrm{GS}}$ & $Q_{V}$
  & $\Delta E/N$ & $\Delta\mathbf F$ \\
\midrule
1 & 1--150     & B, $\chi$, $\eta$, $s$ & 0 & 1 & 20 $\to$ 0.1  &  --  & -- & 2 & 2 & --    & -- \\
2 & 151--250   & B, $\chi$, $\eta$ & 0 & 1 & 20 $\to$ 0.1  &  --  & -- & 2 & 2 & 10000 & 10 \\
3 & 251--650   & B, $\chi$, $\eta$, $s$ & 0 & 1 & 20 $\to$ 0.1  &  --  & -- & 2 & 2 & 10    & 10 \\
4 & 651--1000  & SR               & 1 & 1 & 0.1           &   5  & 10 & --& --& --    & -- \\
5 & 1001--1450 & all              & 1 & 1 & 20 $\to$ 0.1  &  10  & 20 & 2 & 2 & 1000  &  2 \\
6 & 1451--1650 & all              & 1 & 1 & 0.1           &  10  & 20 & 20 & 20 & 30000 & 30 \\
\bottomrule
\end{tabular}
\end{table*}

\clearpage
\bibliography{references}